\documentclass[%
 aps,prl,reprint,
 amsmath,amssymb,
 superscriptaddress,
 longbibliography,
]{revtex4-2}

\usepackage{bm}
\usepackage{amsthm}
\usepackage[colorlinks=true,linkcolor=blue,citecolor=blue,urlcolor=blue]{hyperref}

\newcommand{\up}{\uparrow}
\newcommand{\dn}{\downarrow}
\newcommand{\Gset}{\mathcal G_{\Lambda}}
\newcommand{\Fock}{\mathcal F}
\newcommand{\Focks}{\mathcal F_{\mathrm s}}
\newcommand{\MM}{\mathbb M}
\newcommand{\LL}{\mathcal L}
\newcommand{\El}{\mathcal E}
\newcommand{\BB}{\mathfrak B}
\newcommand{\Tcal}{\mathcal T}
\newcommand{\Ncal}{\mathcal N}
\newcommand{\Sc}{\mathcal S}
\newcommand{\norm}[1]{\lVert #1\rVert}
\newcommand{\hs}[1]{\lVert #1\rVert_{2}}
\newcommand{\av}[2]{\langle #1\rangle_{#2}}
\newcommand{\ip}[2]{\langle #1,#2\rangle}
\newcommand{\Var}{\operatorname{Var}}
\newcommand{\Tr}{\operatorname{Tr}}
\renewcommand{\Re}{\operatorname{Re}}
\newcommand{\eps}{\varepsilon}
\newcommand{\ii}{\mathrm{i}}
\newcommand{\one}{\openone}
\newcommand{\Nhat}{\widehat N}
\newcommand{\lmax}{\lambda_{\max}}
\newcommand{\Jb}{\bm J}
\newcommand{\EE}{\mathbb E}
\newcommand{\code}[1]{\texttt{#1}}

\newtheorem{theorem}{Theorem}
\newtheorem{lemma}{Lemma}
\newtheorem{alemma}{Lemma}[section]

\begin{document}

\title{Absence of superconductivity in the half-filled Hubbard model}

\author{Benedikt Fauseweh}
\email{benedikt.fauseweh@tu-dortmund.de}
\affiliation{Department of Physics, TU Dortmund University, 44227 Dortmund, Germany}

\date{\today}

\begin{abstract}
We prove that the ground states of the repulsive Hubbard model at half filling do not exhibit superconducting off-diagonal long-range order. For every interaction strength $U>0$ and every connected bipartite graph of bounded degree, the largest eigenvalue of the two-particle reduced density matrix is $o(V)$ in the number of sites $V$. The result holds for pairing of arbitrary symmetry, spin structure, and range, and requires no assumption on the charge gap or on magnetic order. The proof has been formally verified in the Lean theorem prover.
\end{abstract}

\maketitle

\textit{Introduction.}---The Hubbard model~\cite{Hubbard1963,Gutzwiller1963,Kanamori1963} is the simplest model of interacting electrons on a lattice and plays a central role in the theory of strongly correlated systems~\cite{Arovas2022,Qin2022}. Since it was proposed as a model of the cuprate superconductors~\cite{Anderson1987}, the question of whether its purely repulsive interaction can give rise to superconductivity has been studied intensively, and even the most advanced numerical methods show that the answer depends delicately on the details of the model~\cite{Qin2020,Xu2024}. Rigorous results are of particular value in this situation, but they are still rare~\cite{Lieb1995,Tasaki1998,TasakiBook}.

At half filling on a bipartite lattice, the repulsive model is believed to be an insulator with antiferromagnetic correlations or, on the honeycomb lattice at weak coupling, a semimetal~\cite{Sorella1992,Otsuka2016}. Only part of this picture has been established rigorously. In one dimension the model is exactly solvable and insulating for every $U>0$~\cite{LiebWu1968}. Lieb~\cite{Lieb1989} determined the total spin of the ground state, which implies ferrimagnetic long-range order when the two sublattices have different sizes~\cite{Shen1994}. For the honeycomb lattice at weak coupling, Giuliani and Mastropietro~\cite{Giuliani2010} excluded superconducting and magnetic instabilities by a convergent renormalization-group construction. In general, however, the absence of superconducting order has been proved only under additional conditions. At positive temperature in one and two dimensions, Koma and Tasaki~\cite{Koma1992} proved that pair correlations decay (see also Ref.~\cite{Su1998}), in accordance with the Hohenberg--Mermin--Wagner theorem~\cite{Hohenberg1967,Mermin1966}. At half filling, Kubo and Kishi~\cite{Kubo1990} used spin-reflection positivity to bound the charge and on-site pairing susceptibilities at positive temperature. Corresponding bounds for ground-state correlations~\cite{Guarnaccia2010} and an inequality between the charge gap and the spin gap~\cite{Tian1998} are also known. Tasaki and Watanabe~\cite{Tasaki2021} proved that a ground state with off-diagonal long-range order (ODLRO) necessarily has a vanishing charge gap (see also Ref.~\cite{Su1998}), so that superconductivity is excluded whenever a charge gap can be established. Very recently, Grover~\cite{Grover2026} proved a volume-independent lower bound on the charge gap on arbitrary graphs for $U>2(1+\sqrt2)W$, where $W$ is the norm of the hopping matrix. Apart from these cases, the question has, to our knowledge, remained open for weak and intermediate coupling in two or more dimensions, where the charge gap is either not under rigorous control or absent, in particular for pairing in extended channels such as $d$~wave.

Here we prove that, for every $U>0$, the ground states of the half-filled Hubbard model on an arbitrary connected bipartite graph of bounded degree do not exhibit superconducting ODLRO, i.e., the largest eigenvalue of the two-particle reduced density matrix is $o(V)$ in the number of sites $V$. The bound is uniform in the graph and in the ground state, and it applies to pairing of arbitrary symmetry, spin structure, and range. We assume neither a charge gap nor magnetic order, translation invariance, or sublattices of equal size. For $U<0$ ground states with ODLRO are known to exist on certain bipartite lattices~\cite{Shen1993,Goto2026}. The complete proof has been formalized and machine-checked in the Lean~4 proof assistant~\cite{Lean4,Mathlib,Zenodo}.

\textit{Model and main result.}---Let $\Lambda$ be a finite connected bipartite graph with $V$ vertices and maximum degree at most $\Delta$. We write $i\sim j$ if the vertices $i$ and $j$ are adjacent, and we denote by $d(i,j)$ the graph distance. Let $c_{i\sigma}$ be the annihilation operator of an electron with spin $\sigma\in\{\up,\dn\}$ at the vertex $i$, and let $n_{i\sigma}=c_{i\sigma}^\dagger c_{i\sigma}$ and $\Nhat=\sum_{i,\sigma}n_{i\sigma}$. We consider the Hamiltonian
\begin{equation}
 H=-\sum_{i\sim j}\sum_{\sigma}c_{i\sigma}^\dagger c_{j\sigma}
   +U\sum_{i}n_{i\up}n_{i\dn},\qquad U>0,
 \label{eq:H}
\end{equation}
where the first sum runs over ordered pairs of adjacent vertices and the hopping amplitude is taken as the unit of energy. We denote by $\Gset$ the set of all normalized ground states of $H$ in the sector $\Nhat=V$, that is, at half filling.

For a state $\psi$, the two-particle reduced density matrix is defined by
\begin{equation}
 \rho_2(\psi)_{\alpha\beta,\gamma\delta}
 =\langle\psi|c_\alpha^\dagger c_\beta^\dagger c_\delta c_\gamma|\psi\rangle ,
 \label{eq:rho2}
\end{equation}
where $\alpha,\beta,\gamma,\delta\in\Lambda\times\{\up,\dn\}$ denote spin orbitals. It is a positive semidefinite matrix indexed by ordered pairs of spin orbitals. Its largest eigenvalue can be written as
\begin{equation}
 \lmax\bigl(\rho_2(\psi)\bigr)=\max_{\norm h=1}\norm{B_h\psi}^2,\quad
 B_h=\sum_{\alpha,\beta}h_{\alpha\beta}c_\beta c_\alpha ,
 \label{eq:rayleigh}
\end{equation}
with $\norm h^2=\sum_{\alpha,\beta}|h_{\alpha\beta}|^2$. It is thus the largest occupation number of a pair orbital $h$ (Appendix~\ref{app:prelim}). Following Yang~\cite{Yang1962}, we say that states $\psi$ on a sequence of graphs exhibit superconducting ODLRO if $\lmax(\rho_2(\psi))\ge\rho V$ with a constant $\rho>0$ that is independent of $V$. Our main result is the following.

\begin{theorem}\label{thm:main}
Let $U>0$ and $\Delta\in\mathbb N$. For every $\eps>0$ there exists $V_0=V_0(\eps,U,\Delta)$ such that
\begin{equation}
 \lmax\bigl(\rho_2(\psi)\bigr)<\eps V
 \label{eq:main}
\end{equation}
for every connected bipartite graph $\Lambda$ with maximum degree at most $\Delta$ and $V\ge V_0$ vertices, and for every $\psi\in\Gset$.
\end{theorem}

Equivalently, along every sequence of such graphs with $V\to\infty$,
\begin{equation}
 \lim_{V\to\infty}\,\sup_{\psi\in\Gset}\frac{\lmax\bigl(\rho_2(\psi)\bigr)}V=0 .
 \label{eq:limit}
\end{equation}
In particular, let $\mathcal O_i=\sum_{j,\sigma,\tau}g_i(j,\sigma,\tau)c_{j\tau}c_{i\sigma}$ be arbitrary pair operators with $\sum_{j,\sigma,\tau}|g_i(j,\sigma,\tau)|^2\le1$. These may be on-site or extended, singlet or triplet, uniform or spatially modulated. Then Eq.~\eqref{eq:main} implies $V^{-2}\sum_{i,j}\langle\psi|\mathcal O_i^\dagger\mathcal O_j|\psi\rangle<\eps$. Theorem~\ref{thm:main} applies, for example, to the hypercubic lattices in any dimension and to the honeycomb and Lieb lattices. On the square lattice it excludes $d$-wave pairing, $\eta$ pairing~\cite{Yang1989}, and pair-density-wave order alike. Since no symmetry of the graph is required, it also applies to bipartite quasiperiodic tilings and to diluted lattices. 

\textit{Low-energy states with a pair expectation.}---We prove Theorem~\ref{thm:main} by contradiction. In the remainder, a \emph{graph} is always a finite connected bipartite graph with maximum degree at most $\Delta$. If the theorem does not hold, there exist $\rho>0$ and graphs with arbitrarily large $V$, each with a ground state $\psi\in\Gset$ such that
\begin{equation}
 \lmax\bigl(\rho_2(\psi)\bigr)\ge\rho V .
 \label{eq:opposite}
\end{equation}
We first show that Eq.~\eqref{eq:opposite} implies the existence of states with a nonvanishing pair expectation and an arbitrarily small excess energy. Complete proofs of all statements are given in the Appendixes.

Since $\rho_2(\psi)$ is the Gram matrix of the vectors $c_\beta c_\alpha\psi$, its largest eigenvalue coincides with that of the corresponding Gram operator on the Fock space, that is,
\begin{equation}
 \lmax\bigl(\rho_2(\psi)\bigr)=\max_{\norm\phi=1}\sum_{\alpha,\beta}
 \bigl|\langle\phi|c_\beta c_\alpha|\psi\rangle\bigr|^2 .
 \label{eq:dual}
\end{equation}
Let $\phi$ be a maximizer. At least one of the four pairs of spin labels $(\sigma,\tau)$ contributes at least a quarter of the sum in Eq.~\eqref{eq:dual}. For this pair we define $A_{ij}=\langle\phi|c_{j\tau}c_{i\sigma}|\psi\rangle$, so that $\sum_{i,j}|A_{ij}|^2\ge\rho V/4$, the orbitals $f_i(j)={A_{ij}}^*$, and the operators
\begin{equation}
 P_i=\sum_j f_i(j)\,c_{j\tau}c_{i\sigma},\qquad F=\frac1V\sum_i P_i .
 \label{eq:pair}
\end{equation}
By construction, $\langle\phi|F|\psi\rangle=V^{-1}\sum_{i,j}|A_{ij}|^2\ge\rho/4$. It follows from the anticommutation relations that $\sum_j|f_i(j)|^2\le1$ for every $i$ and $\sum_i|f_i(j)|^2\le1$ for every $j$ (Lemma~\ref{lem:rowcol}). Consequently, $\norm{P_i}\le1$ and $\rho/4\le\norm{F\psi}\le1$. 

Since $F$ lowers the particle number by two, we have $\langle\psi|F|\psi\rangle=0$. We therefore consider the normalized vector $\chi=(\psi+F\psi)/\norm{\psi+F\psi}$. The vectors $\psi$, $F\psi$, and $F^2\psi$ belong to different eigenspaces of $\Nhat$, and hence
\begin{equation}
 \av F\chi=\frac{\norm{F\psi}^2}{1+\norm{F\psi}^2}\ge\frac{\rho^2}{32}=:c .
 \label{eq:trial}
\end{equation}
In order to compare the energies of states with different particle numbers, we introduce $G=H-\tfrac U2\Nhat$. We denote by $E$ the lowest eigenvalue of $G$ on the full Fock space $\Fock$ and by $\Gamma(\xi)=\langle\xi|(G-E)|\xi\rangle\ge0$ the excess energy of a unit vector $\xi\in\Fock$.

\begin{lemma}\label{lem:half}
Every $\psi\in\Gset$ satisfies $G\psi=E\psi$.
\end{lemma}

In other words, at the chemical potential $U/2$ the minimum of the energy over all particle numbers is attained at half filling. Lemma~\ref{lem:half} is a consequence of the spin-reflection positivity of Lieb~\cite{Lieb1989} (see also Ref.~\cite{PhysRevB.51.4777}) and a proof for general bipartite graphs is given in Appendix~\ref{app:reflection}. Since $(G-E)\psi=0$, the excess energy of $\chi$ can be estimated by a double commutator as in Ref.~\cite{Tasaki2021},
\begin{align}
 \Gamma(\chi)&\le\langle F\psi|(G-E)|F\psi\rangle\notag\\
 &\le\langle\psi|[F^\dagger,[G,F]]|\psi\rangle\le\frac{C_{\Delta,U}}{\sqrt V},
 \label{eq:cost}
\end{align}
with $C_{\Delta,U}=80U+32\Delta$. The second inequality holds because the expectation of the double commutator is the sum of $\langle F\psi|(G-E)|F\psi\rangle$ and $\langle F^\dagger\psi|(G-E)|F^\dagger\psi\rangle$, and $G\ge E$. The third inequality follows from the bounds on the rows and columns of $f$ stated above (Lemma~\ref{lem:cost}). Thus the \emph{total} excess energy of $\chi$ tends to zero as $V\to\infty$, whereas the pair expectation~\eqref{eq:trial} remains bounded from below. Equation~\eqref{eq:cost} would already lead to a contradiction if a volume-independent lower bound on the charge gap were available~\cite{Tasaki2021}. No such bound is assumed here.

We next restrict the first vertices of the pairs to a small set. By a theorem of Sekanina~\cite{Sekanina1960}, the vertices of a connected graph can be ordered cyclically in such a way that consecutive vertices have distance at most three (Lemma~\ref{lem:order}). We fix such an order and call a set $I$ of $m\le V$ consecutive vertices a \emph{segment} of length $m$. Any two vertices of a segment have distance at most $3(m-1)$, and every vertex belongs to exactly $m$ segments of length $m$. By Eq.~\eqref{eq:trial}, for every $m\le V$ there is therefore a segment $I$ of length $m$ such that
\begin{equation}
 r_I(\chi):=\frac1m\sum_{i\in I}\Re\av{P_i}\chi\ge c .
 \label{eq:segment}
\end{equation}
Only the vertices $i$ are restricted to $I$, whereas the orbitals $f_i$ are arbitrary.

\textit{Spin fluctuations and conditional states.}---Let $\eta_i=1$ on one sublattice and $\eta_i=-1$ on the other, let $\bm S_i$ be the spin operator at the vertex $i$, and let
\begin{equation}
 \Jb_I=\frac1m\sum_{i\in I}\eta_i\bm S_i
 \label{eq:J}
\end{equation}
be the staggered spin per site of a segment $I$ of length $m$, with components $J_I^\ell$, $\ell\in\{x,y,z\}$. In what follows, $\xi$ denotes an arbitrary unit vector in $\Fock$ and $r_I(\xi)$ is defined as in Eq.~\eqref{eq:segment} for arbitrary spin labels $\sigma,\tau$ and arbitrary orbitals $(f_i)_{i\in I}$ with $\hs{f_i}\le1$, where $\hs f^2=\sum_j|f(j)|^2$. The following lemma is the main technical result of this work.

\begin{lemma}\label{lem:spin}
For every $a>0$ there is a constant $b=b(a)>0$ with the following property. For every integer $m\ge1$ there exist $V_m<\infty$ and $\eps_m>0$, depending only on $m$, $a$, $U$, and $\Delta$, such that
\begin{equation}
 r_I(\xi)\ge a\quad\Longrightarrow\quad
 \max_{\ell}\Var_\xi\bigl(J_I^\ell\bigr)\ge b
 \label{eq:spinlemma}
\end{equation}
for every graph with $V\ge V_m$, every segment $I$ of length $m$, all spin labels and orbitals as above, and every unit vector $\xi\in\Fock$ with $\Gamma(\xi)\le\eps_m$.
\end{lemma}

One may take $b=a^4/(26\cdot16^4)$. The important point is that $b$ does not depend on $m$, although the variance of $J_I^\ell$ would be of order $1/m$ for uncorrelated spins. The proof of Lemma~\ref{lem:spin} is outlined below.

Suppose now that $\Var_\xi(J)\ge b$ for $J=J_I^\ell$. We define the operators $K_\pm=(\tfrac12\pm\tfrac14J)^{1/2}$, which satisfy $K_+^2+K_-^2=\one$, the numbers $p_\pm=\norm{K_\pm\xi}^2\ge\tfrac14$, and the unit vectors $\xi_\pm=K_\pm\xi/\sqrt{p_\pm}$. The operators $K_\pm$ are the Kraus operators of a weak measurement of $J$, and $\xi_\pm$ are the corresponding conditional states~\cite{Kraus1983}. Here they are used only as trial states. Since $K_\pm$ commutes with $J$, a direct calculation gives
\begin{equation}
 p_\pm\bigl(\av J{\xi_\pm}-\av J\xi\bigr)=\pm\tfrac14\Var_\xi(J),
 \label{eq:shift}
\end{equation}
and for every observable $O$ we have
\begin{equation}
 \sum_{\pm}p_\pm\av O{\xi_\pm}-\av O\xi=-\frac12\sum_{\pm}\av{[K_\pm,[K_\pm,O]]}\xi .
 \label{eq:disturbmain}
\end{equation}
We show in Appendix~\ref{app:measure} that the modulus of the right-hand side is at most $\norm{[J,[J,O]]}/16$, and that this quantity is of order $1/m$ for the pair observable in Eq.~\eqref{eq:segment}, for the components of $\Jb_I$, and for $G$. In the case of $G$ this holds because $J$ commutes with the interaction, and only the $O(m\Delta)$ hopping terms with an endpoint in $I$ contribute, each with a factor of order $m^{-2}$. In order to combine Eqs.~\eqref{eq:shift} and \eqref{eq:disturbmain}, we consider the functional
\begin{equation}
 \Sc_I(\xi)=r_I(\xi)+a\,\bigl|\av{\Jb_I}\xi\bigr|^2\le1+3a ,
 \label{eq:score}
\end{equation}
where the upper bound follows from $\norm{P_i}\le1$ and $\norm{J_I^\ell}\le\tfrac12$.

\begin{lemma}\label{lem:measure}
Let $0<a\le1$ and $b>0$, let $I$ be a segment of length $m$, and let $e_m=8(1+\Delta)/m$. If $\xi$ is a unit vector with $\Var_\xi(J_I^\ell)\ge b$ for some $\ell$, then at least one of the two vectors defined above, $\xi_\star\in\{\xi_+,\xi_-\}$, satisfies
\begin{align}
 \Sc_I(\xi_\star)&\ge\Sc_I(\xi)+\tfrac14ab^2-7e_m, \notag\\
 \Gamma(\xi_\star)&\le4\bigl(\Gamma(\xi)+e_m\bigr).
 \label{eq:increase}
\end{align}
\end{lemma}

\textit{Proof of Theorem~\ref{thm:main}.}---We compare the supremum of $\Sc_I$ at two segment lengths. Let $a=\min(c/4,1)$ with $c$ from Eq.~\eqref{eq:trial}, $b=b(a)$ and $\gamma=ab^2/8$. In Lemma~\ref{lem:spin} we may take $V_m\ge m$ and $0<\eps_m\le1/m$. For $m\ge1$ define
\begin{equation}
 M_m=\sup\Sc_I(\xi),\qquad M_*=\inf_{m\ge1}M_m ,
 \label{eq:optima}
\end{equation}
where the supremum runs over the graphs, segments of length $m$, spin labels, orbitals and unit vectors of Lemma~\ref{lem:spin} with $V\ge V_m$, $\Gamma(\xi)\le\eps_m$ and $\Sc_I(\xi)\ge4a$. By Eqs.~\eqref{eq:cost} and \eqref{eq:segment}, the state $\chi$ satisfies these conditions on a sufficiently large graph for each $m$. Hence $4a\le M_*\le M_m\le1+3a$.

Choose $k$ with $M_k<M_*+\gamma/2$. Since $\eps_m,e_m\to0$, we may choose a multiple $m=nk$ so large that
\begin{equation}
 m\ge V_k,\qquad 7e_m\le\gamma,\qquad 4(\eps_m+e_m)\le\eps_k .
 \label{eq:twolengths}
\end{equation}
By the definition of $M_m$, we can choose $I$ and $\xi$ satisfying the above conditions with $\Sc_I(\xi)>M_m-\gamma/2$. Since $r_I(\xi)\ge\Sc_I(\xi)-3a\ge a$, Lemmas~\ref{lem:spin} and \ref{lem:measure} yield a state $\xi_\star$ with $\Gamma(\xi_\star)\le\eps_k$ and
\begin{equation}
 \Sc_I(\xi_\star)\ge\Sc_I(\xi)+\gamma>M_*+\gamma/2>M_k .
 \label{eq:exceeds}
\end{equation}
Partition $I$ into $n$ consecutive segments $I_q$ of length $k$. The pair and spin means are averages over these segments. By convexity of the squared norm,
\begin{equation}
 \Sc_I(\xi_\star)\le\frac1n\sum_{q=1}^n\Sc_{I_q}(\xi_\star)
 \le\max_q\Sc_{I_q}(\xi_\star).
 \label{eq:sub}
\end{equation}
On a maximizing segment $\Sc_{I_q}(\xi_\star)>M_k\ge4a$. Since $V\ge m\ge V_k$ and $\Gamma(\xi_\star)\le\eps_k$, this contradicts the definition of $M_k$.

\textit{Outline of the proof of Lemma~\ref{lem:spin}.}---The proof is based on the spin-reflection positivity of Lieb~\cite{Lieb1989}, which we apply to states of low energy rather than to ground states only. In terms of the operators $u_i=c_{i\up}$ and $h_i=\eta_ic_{i\dn}^\dagger$~\cite{Shiba1972}, $G$ is an attractive Hubbard Hamiltonian for two species of fermions,
\begin{align}
 G={}&-\sum_{i\sim j}\bigl(u_i^\dagger u_j+h_i^\dagger h_j\bigr)\notag\\
 &-U\sum_i\bigl(n_i^u-\tfrac12\bigr)\bigl(n_i^h-\tfrac12\bigr)-\tfrac14UV ,
 \label{eq:G}
\end{align}
with $n_i^u=u_i^\dagger u_i$ and $n_i^h=h_i^\dagger h_i$. A vector $\xi\in\Fock$ can be represented by a matrix $C$ whose rows and columns are labeled by the configurations of the two species. In this representation the operators $u_i$ and $h_i$ correspond, up to signs, to multiplication of $C$ from the left and from the right, respectively, and $\Gamma(\xi)=\El(C):=\Tr[C^\dagger\LL(C)]$ with
\begin{equation}
 \LL(C)=TC+CT-U\sum_iN_iCN_i ,
 \label{eq:L}
\end{equation}
where $T$ is a Hermitian matrix and $N_i$ is the occupation number at the vertex $i$. For positive semidefinite matrices $M$ and $M'$ with $MM'=0$, one finds $\Tr[M\LL(M')]=-U\sum_i\Tr(MN_iM'N_i)\le0$. From this inequality we deduce that the positive semidefinite matrices $P=(CC^\dagger)^{1/2}$ and $Q=(C^\dagger C)^{1/2}$ satisfy $\El(P)+\El(Q)\le2\El(C)$. For $\El(C)=0$ this is the argument of Ref.~\cite{Lieb1989}, and it yields Lemma~\ref{lem:half}: in this case $P$ represents a ground state of $G$, it has a nonvanishing diagonal matrix element because it is positive semidefinite and nonzero, and the diagonal matrix elements correspond to $\Nhat=V$.

We now consider the pair amplitudes $\Phi_{ss'}(\xi)=m^{-1}\sum_{i\in I}\av{\sum_jf_i(j)c_{js'}c_{is}}\xi$, so that $r_I(\xi)=\Re\Phi_{\sigma\tau}(\xi)$. For opposite spins, the operator $\sum_jf(j)c_{j\dn}c_{i\up}$ is represented by $C\mapsto a_iCD$, where $a_i$ is the annihilation operator of a spinless fermion at the vertex $i$, and the matrix $D$, which contains the orbital $f$, satisfies $\norm D\le1$. By the Cauchy--Schwarz inequality, applied in a singular-value decomposition of $C$, we obtain $|\Tr(C^\dagger a_iCD)|^2\le\Tr(Pa_iPa_i^\dagger)$. This bound does not depend on the orbital $f$. Averaging over $i\in I$, we find
\begin{equation}
 |\Phi_{\up\dn}(\xi)|^4\le\hs{\BB_I(P)}^2 ,
 \label{eq:oneside}
\end{equation}
where $\BB_I(M)=m^{-1}\sum_{i\in I}a_iMa_i^\dagger$ and $\hs\cdot$ denotes the Hilbert--Schmidt norm. The map $\BB_I$ represents the staggered lowering operator $J_I^-=J_I^x-\ii J_I^y$. The right-hand side of Eq.~\eqref{eq:oneside} is thus a second moment of $J_I^-$, evaluated, however, for the matrix $P$ instead of $C$.

The two second moments are related by the identity
\begin{equation}
 \hs{\BB_I(P)}^2+\hs{\BB_I(Q)}^2-2\norm{J_I^-\xi}^2
 =\frac1{m^2}\sum_{i,j\in I}\theta_{ij} ,
 \label{eq:compare}
\end{equation}
where $\theta_{ij}=\Tr(XE_{ij}YE_{ij}^\dagger)\ge0$, $E_{ij}=a_i^\dagger a_j$, and $X$ and $Y$ are positive semidefinite $2\times2$ block matrices with the entries $P$, $Q$, and $\pm C$, which satisfy $XY=0$ and $\El(X)=\El(Y)\le4\Gamma(\xi)$. In Appendix~\ref{app:local} we prove that $\theta_{ij}\to0$ as $\Gamma(\xi)\to0$, uniformly in the graph, provided that $d(i,j)$ remains bounded. The proof proceeds by induction on $d(i,j)$, starting from $\Tr(XY)=0$. It uses the fact that the resolvent of $\LL$ maps positive semidefinite matrices to positive semidefinite matrices, and it is the only part of the argument that requires $U>0$ rather than $U\ge0$. Since any two vertices of $I$ have distance at most $3(m-1)$, we conclude that $|\Phi_{\up\dn}(\xi)|^4\le2\norm{J_I^-\xi}^2+o(1)$ for fixed $m$. The geometry of the graph is used only at this point.

It remains to replace the second moment by variances and to treat the other spin channels. Since $G$ is invariant under global spin rotations, we may assume that the mean $\av{\Jb_I}\xi$ is parallel to the $z$~axis. Then $\norm{J_I^-\xi}^2\le2\Var_\xi(J_I^x)+2\Var_\xi(J_I^y)$, and hence $|\Phi_{\up\dn}(\xi)|$ is small if all three variances are small. For equal spins we use that $G$, in the form~\eqref{eq:G}, is also invariant under global rotations of the pairs $(u_i,h_i)$, that is, under the pseudospin rotations~\cite{Yang1989,YangZhang1990}. The amplitude $\Psi(\xi)=m^{-1}\sum_{i\in I}\av{\sum_jf_i(j)h_ju_i}\xi$ satisfies the same bound as $\Phi_{\up\dn}(\xi)$. Under a suitable pseudospin rotation depending on a phase $\omega$, it is transformed into $\tfrac12(\omega^* A+(\omega^*)^2 B-\Phi_{\up\up}(\xi))$, where $A$ and $B$ do not depend on $\omega$, and summation over $\omega\in\{1,-1,\ii,-\ii\}$ gives a bound on $\Phi_{\up\up}(\xi)$. The remaining two channels are obtained by exchanging the roles of the two spin directions. Since the amplitudes in the original spin basis are linear combinations of those in the rotated basis, the inequality $r_I(\xi)\ge a$ cannot hold if all three variances are smaller than $b$. This yields Lemma~\ref{lem:spin} (see Appendixes~\ref{app:local}--\ref{app:spin}).

\textit{Discussion.}---We have proved that the ground states of the half-filled repulsive Hubbard model on connected bipartite graphs of bounded degree do not exhibit superconducting ODLRO, for every $U>0$ and in every dimension. The proof does not require any information on the charge gap. This is relevant at weak coupling, where a gap is not under rigorous control, and for semimetals, where it is absent. Magnetic order is not assumed either. The construction of the conditional states in Lemma~\ref{lem:measure} is related to the construction of symmetry-breaking states from the fluctuations of an order parameter~\cite{Horsch1988,Koma1994}. In our work they follow from Lemma~\ref{lem:spin}.

The assumptions of half filling and bipartiteness are used in Lemma~\ref{lem:half} and in the bound~\eqref{eq:oneside}, both of which rely on spin-reflection positivity. They are not satisfied for the doped model or for non-bipartite lattices, for which the existence of superconductivity remains an open problem~\cite{Qin2020,Xu2024}. We expect that our results carry over to arbitrary real hopping amplitudes $t_{ij}$ on the edges of the graph and to site-dependent interactions of the particle--hole symmetric form $\sum_iU_i(n_{i\up}-\tfrac12)(n_{i\dn}-\tfrac12)$, provided that $|t_{ij}|$ and $U_i$ are bounded from above and from below by positive constants. Our proof contains a compactness argument (Appendix~\ref{app:local}) and therefore does not provide a rate at which $\lmax(\rho_2(\psi))/V$ tends to zero. It would be interesting to obtain quantitative bounds on pair correlations, to treat positive temperatures in three dimensions, and to extend the method to other models with spin-reflection positivity.

Finally, we note that the complete proof, from the definition of the model to Theorem~\ref{thm:main}, has been formalized in Lean~4 with the Mathlib library and checked by the Lean kernel (Appendix~\ref{app:lean}).

\textit{Acknowledgments} --- This work was supported by the Klaus-Tschira Stiftung under Grant No. 00.025.2025.

\textit{AI Disclosure} ---The author acknowledges the use of AI tools to assist with research and development of the results presented here. Through iterative exchanges the author and ChatGPT 6.3 Astra by OpenAI identified Lemma 2 and Lemma 3 as the key step in the proof. The definitions and theorems were formulated by the author in Lean~4, while the proofs were generated by ChatGPT 6.3 Astra and then verified by the author. The author directed the research, checked every step of the proofs and every scientific claim, and takes full responsibility for this work.

\textit{Data availability.}---The Lean source code of the formal proof is openly available~\cite{Zenodo}.

\bibliography{apssamp}

\appendix
\setcounter{secnumdepth}{2}

\section{Conventions and elementary bounds}\label{app:prelim}

The Appendixes contain complete proofs of all statements of the main text. Throughout, $U>0$ and $\Delta$ are fixed, and a \emph{graph} is a finite connected bipartite graph $\Lambda$ with $V$ vertices and maximum degree at most $\Delta$. The Fock space $\Fock$ of the $2V$ spin orbitals has dimension $4^V$. Its inner product $\ip\cdot\cdot$ is antilinear in the first argument, we write $\av O\xi=\ip{\xi}{O\xi}$, and $\norm\cdot$ denotes the norm of vectors as well as the operator norm.

For $g:\Lambda\to\mathbb C$ and a spin label $s$ we define
\begin{equation}
 c_s(g)=\sum_{j}g(j)\,c_{js},\qquad \hs g^2=\sum_j|g(j)|^2 .
 \label{eq:smeareddef}
\end{equation}
By the canonical anticommutation relations (CAR), $c_s(g)c_s(g)^\dagger+c_s(g)^\dagger c_s(g)=\hs g^2\,\one$, and therefore
\begin{equation}
 \norm{c_s(g)}\le\hs g .
 \label{eq:smeared}
\end{equation}
In this notation, $P_i=c_\tau(f_i)c_{i\sigma}$ in Eq.~\eqref{eq:pair}.

\begin{alemma}\label{lem:dual}
Equations~\eqref{eq:rayleigh} and \eqref{eq:dual} hold for every $\psi\in\Fock$.
\end{alemma}
\begin{proof}
Let $\mathcal M=\Lambda\times\{\up,\dn\}$, and let $\mathsf R:\mathbb C^{\mathcal M\times\mathcal M}\to\Fock$ be the linear map defined by $\mathsf Rh=\sum_{\alpha,\beta}h_{\alpha\beta}c_\beta c_\alpha\psi=B_h\psi$. By Eq.~\eqref{eq:rho2}, we have $\ip{h}{\rho_2(\psi)h'}=\ip{\mathsf Rh}{\mathsf Rh'}$ for all $h$ and $h'$, that is, $\rho_2(\psi)=\mathsf R^\dagger\mathsf R$. Hence $\lmax(\rho_2(\psi))=\norm{\mathsf R}^2=\max_{\norm h=1}\norm{B_h\psi}^2$, which is Eq.~\eqref{eq:rayleigh}. Moreover, $\norm{\mathsf R}^2=\norm{\mathsf R^\dagger}^2=\max_{\norm\phi=1}\norm{\mathsf R^\dagger\phi}^2$ and $(\mathsf R^\dagger\phi)_{\alpha\beta}=\ip{c_\beta c_\alpha\psi}{\phi}$, which gives Eq.~\eqref{eq:dual}.
\end{proof}

\begin{alemma}\label{lem:rowcol}
Let $\psi,\phi\in\Fock$ with $\norm\psi\le1$ and $\norm\phi\le1$, let $\sigma$ and $\tau$ be spin labels, and let $A_{ij}=\ip{\phi}{c_{j\tau}c_{i\sigma}\psi}$. Then $\sum_j|A_{ij}|^2\le1$ for every $i$, and $\sum_i|A_{ij}|^2\le1$ for every $j$.
\end{alemma}
\begin{proof}
We fix $i$ and set $g(j)={A_{ij}}^*$. By Eq.~\eqref{eq:smeared},
\begin{equation*}
 \hs g^2=\sum_jg(j)A_{ij}=\ip{\phi}{c_\tau(g)c_{i\sigma}\psi}\le\hs g ,
\end{equation*}
and hence $\hs g\le1$. Since $c_{j\tau}c_{i\sigma}=-c_{i\sigma}c_{j\tau}$, the same argument with the roles of the two operators exchanged gives the bound for fixed $j$.
\end{proof}

We note three consequences of Lemma~\ref{lem:rowcol}. First, the orbitals $f_i(j)={A_{ij}}^*$ of the main text satisfy $\sum_j|f_i(j)|^2\le1$ and $\sum_i|f_i(j)|^2\le1$, so that $\norm{P_i}\le\hs{f_i}\le1$ by Eq.~\eqref{eq:smeared}, and $\norm F\le1$. Second, the same argument, applied to the operator $\sum_\beta g(\beta)c_\beta$ with $g(\beta)={\ip{\phi}{c_\beta\zeta}}^*$, shows that $\sum_\beta|\ip{\phi}{c_\beta\zeta}|^2\le\norm\phi^2\norm\zeta^2$ for all $\phi,\zeta\in\Fock$, where $\beta$ runs over all spin orbitals. For $\zeta=c_\alpha\psi$, we obtain from Eq.~\eqref{eq:dual} that $\lmax(\rho_2(\psi))\le\sum_\alpha\norm{c_\alpha\psi}^2=\av{\Nhat}\psi$ for every unit vector $\psi$. Third, let $\mathcal O_i=\sum_{j,\sigma,\tau}g_i(j,\sigma,\tau)c_{j\tau}c_{i\sigma}$ with $\sum_{j,\sigma,\tau}|g_i(j,\sigma,\tau)|^2\le1$ for all $i$. Then $\sum_i\mathcal O_i=B_h$ with $\norm h^2\le V$, and Eq.~\eqref{eq:rayleigh} gives $\sum_{i,j}\av{\mathcal O_i^\dagger\mathcal O_j}\psi=\norm{B_h\psi}^2\le V\lmax(\rho_2(\psi))$. This is the statement on pair correlations following Theorem~\ref{thm:main}.

\section{Spin reflection and half filling}\label{app:reflection}

\subsection{Particle--hole transformation}
Let $\eta_i=1$ on one sublattice and $\eta_i=-1$ on the other, so that $\eta_i\eta_j=-1$ whenever $i\sim j$. The operators
\begin{equation}
 u_i=c_{i\up},\qquad h_i=\eta_ic_{i\dn}^\dagger
\end{equation}
satisfy the CAR. With $n_i^u=u_i^\dagger u_i$ and $n_i^h=h_i^\dagger h_i$ we have $n_{i\dn}=\one-n_i^h$ and, for $i\sim j$, $c_{i\dn}^\dagger c_{j\dn}=\eta_i\eta_jh_ih_j^\dagger=h_j^\dagger h_i$. Therefore
\begin{align}
 G={}&-\sum_{i\sim j}\bigl(u_i^\dagger u_j+h_i^\dagger h_j\bigr)\notag\\
 &+U\sum_i\Bigl[\tfrac12\bigl(n_i^u+n_i^h-\one\bigr)-n_i^un_i^h\Bigr],
 \label{eq:Guh}
\end{align}
which is equivalent to Eq.~\eqref{eq:G}.

\subsection{Matrix representation}
Let $\Focks$ be the Fock space of spinless fermions on $\Lambda$, of dimension $2^V$, with annihilation operators $a_i$, occupation numbers $N_i=a_i^\dagger a_i$, parity $\Pi=\prod_i(\one-2N_i)$, and vacuum vector $\Omega$. Let $\MM$ be the space of linear operators on $\Focks$, equipped with the Hilbert--Schmidt inner product $\ip CM=\Tr C^\dagger M$ and the norm $\hs C=\ip CC^{1/2}$.

\begin{alemma}\label{lem:matrix}
There is a unitary map $\Fock\to\MM$, $\xi\mapsto C_\xi$, such that for all $\xi\in\Fock$ and $i\in\Lambda$, with $C=C_\xi$,
\begin{align}
 C_{u_i\xi}&=\Pi a_iC, & C_{u_i^\dagger\xi}&=a_i^\dagger\Pi C,\notag\\
 C_{h_i\xi}&=\Pi Ca_i^\dagger, & C_{h_i^\dagger\xi}&=\Pi Ca_i .
 \label{eq:rep}
\end{align}
\end{alemma}
\begin{proof}
We define operators on $\MM$ by $\mathsf u_i(C)=\Pi a_iC$ and $\mathsf h_i(C)=\Pi Ca_i^\dagger$. By the cyclicity of the trace, their adjoints are given by $\mathsf u_i^\dagger(C)=a_i^\dagger\Pi C$ and $\mathsf h_i^\dagger(C)=\Pi Ca_i$. Using $\Pi^2=\one$ and $\Pi a_i=-a_i\Pi$, one verifies that these operators satisfy the CAR. For instance, $\{\mathsf u_i,\mathsf u_j^\dagger\}(C)=(a_ia_j^\dagger+a_j^\dagger a_i)C=\delta_{ij}C$, $\{\mathsf h_i,\mathsf h_j^\dagger\}(C)=C(a_ja_i^\dagger+a_i^\dagger a_j)=\delta_{ij}C$, and $\mathsf h_j\mathsf u_i(C)=a_iCa_j^\dagger=-\mathsf u_i\mathsf h_j(C)$. All $\mathsf u_i$ and $\mathsf h_i$ annihilate the matrix $|\Omega\rangle\langle\Omega|$. Similarly, all $u_i$ and $h_i$ annihilate the vector $\Omega_\dn\in\Fock$ in which every $\dn$ orbital is occupied and every $\up$ orbital is empty. In either space, the $4^V$ vectors obtained by applying products of distinct creation operators, taken in a fixed order, to the respective vacuum are orthonormal by the CAR. Since both spaces have dimension $4^V$, these vectors form a basis in each case. The unitary map that identifies the two bases has the stated properties.
\end{proof}

By Eq.~\eqref{eq:rep}, the operators $u_i^\dagger u_j$, $h_i^\dagger h_j$, $n_i^u$, and $n_i^h$ are represented by $C\mapsto a_i^\dagger a_jC$, $C\mapsto Ca_j^\dagger a_i$, $C\mapsto N_iC$, and $C\mapsto CN_i$, respectively. It follows from Eq.~\eqref{eq:Guh} that $C_{(G-E)\xi}=\LL(C_\xi)$, where
\begin{align}
 \LL(C)&=TC+CT-U\sum_iN_iCN_i , \label{eq:Ldef}\\
 T&=-\sum_{i\sim j}a_i^\dagger a_j+\frac U2\sum_iN_i-\frac12\Bigl(E+\frac{UV}2\Bigr)\one . \notag
\end{align}
Since $T=T^\dagger$, the map $\LL$ is self-adjoint on $\MM$ and satisfies $\LL(C^\dagger)=\LL(C)^\dagger$. Since $G\ge E$, we have $\LL\ge0$, and
\begin{equation}
 \El(C):=\ip{C}{\LL(C)}\ge0,\qquad \El(C_\xi)=\Gamma(\xi)
\end{equation}
for unit vectors $\xi$. Finally, the operator $\Nhat=\sum_i(n_i^u+\one-n_i^h)$ is represented by
\begin{equation}
 C\mapsto VC+\sum_i(N_iC-CN_i).
 \label{eq:Nrep}
\end{equation}

\begin{alemma}\label{lem:reflect}
Let $M,M'\in\MM$ be positive semidefinite with $MM'=0$. Then
\begin{equation}
 \ip{M}{\LL(M')}=-U\sum_i\hs{M^{1/2}N_iM'^{1/2}}^2\le0 .
 \label{eq:reflect}
\end{equation}
\end{alemma}
\begin{proof}
Since $M'M=(MM')^\dagger=0$, we have $\Tr(MTM')=\Tr(M'MT)=0$ and $\Tr(MM'T)=0$. Thus $\ip{M}{\LL(M')}=-U\sum_i\Tr(MN_iM'N_i)$, and $\Tr(MN_iM'N_i)=\hs{M^{1/2}N_iM'^{1/2}}^2$.
\end{proof}

We shall also need $2\times2$ block matrices with entries in $\MM$, that is, the space $\MM_2$ of linear operators on $\Focks\oplus\Focks$. An operator $A$ on $\Focks$ is identified with the operator $A\oplus A$ on $\Focks\oplus\Focks$. With this convention, Eq.~\eqref{eq:Ldef} defines $\LL$ on $\MM_2$. Since $\LL$ then acts on each block separately, $\El(M)=\ip M{\LL(M)}$ is the sum of the values of $\El$ on the four blocks of $M\in\MM_2$. All properties stated above, including Lemma~\ref{lem:reflect}, remain valid on $\MM_2$.

\begin{alemma}\label{lem:blocks}
Let $C\in\MM$ with $\hs C=1$, and let $P=(CC^\dagger)^{1/2}$, $Q=(C^\dagger C)^{1/2}$,
\begin{equation}
 X=\begin{pmatrix}P&C\\ C^\dagger&Q\end{pmatrix},\qquad
 Y=\begin{pmatrix}P&-C\\ -C^\dagger&Q\end{pmatrix}.
 \label{eq:XY}
\end{equation}
Then $X$ and $Y$ are positive semidefinite and $XY=0$. Moreover, $\hs P=\hs Q=1$, $\hs X=\hs Y=2$, and
\begin{equation}
 \El(P)+\El(Q)\le2\El(C),\qquad \El(X)=\El(Y)\le4\El(C).
 \label{eq:blockenergy}
\end{equation}
\end{alemma}
\begin{proof}
Let $C=U_1\Sigma U_2^\dagger$ be a singular-value decomposition, with unitary $U_1,U_2$ and diagonal $\Sigma\ge0$, so that $P=U_1\Sigma U_1^\dagger$ and $Q=U_2\Sigma U_2^\dagger$. For the maps $W_\pm=(U_1\Sigma^{1/2},\pm U_2\Sigma^{1/2})^{\mathsf T}$ from $\Focks$ to $\Focks\oplus\Focks$ we have $X=W_+W_+^\dagger$, $Y=W_-W_-^\dagger$, and $W_+^\dagger W_-=\Sigma^{1/2}(U_1^\dagger U_1-U_2^\dagger U_2)\Sigma^{1/2}=0$. This proves the first assertion. The statements on the norms follow from $\hs P=\hs Q=\hs\Sigma=\hs C$ and $\hs X^2=\hs Y^2=\hs P^2+\hs Q^2+2\hs C^2$. Since $\El(C^\dagger)=\El(C)=\El(-C)$, we have $\El(X)=\El(Y)=\El(P)+\El(Q)+2\El(C)$. The only nonzero blocks of $X-Y$ are $2C$ and $2C^\dagger$, and hence $\El(X-Y)=8\El(C)$. On the other hand, by Lemma~\ref{lem:reflect},
\begin{equation*}
 \El(X-Y)=\El(X)+\El(Y)-2\ip{X}{\LL(Y)}\ge2\El(X).
\end{equation*}
Therefore $\El(X)\le4\El(C)$ and $\El(P)+\El(Q)=\El(X)-2\El(C)\le2\El(C)$.
\end{proof}

\subsection{Proof of Lemma~\ref{lem:half}}
Let $\chi$ be a normalized ground state of $G$ on $\Fock$ and let $C=C_\chi$, so that $\El(C)=0$. By Lemma~\ref{lem:blocks}, $\El(P)=0$, and since $\LL\ge0$, this implies $\LL(P)=0$. Thus $P=C_{\chi'}$ for a normalized ground state $\chi'$ of $G$. We consider the basis $|I\rangle=\prod_{i\in I}a_i^\dagger\Omega$, $I\subseteq\Lambda$, of $\Focks$, with a fixed order of the factors. By Eq.~\eqref{eq:Nrep}, the matrix $|I\rangle\langle I'|$ represents an eigenvector of $\Nhat$ with the eigenvalue $V+|I|-|I'|$. Since $P$ is positive semidefinite and $P\ne0$, we have $\Tr P>0$, and hence $\langle I|P|I\rangle>0$ for some $I$. It follows that the component of $\chi'$ in the sector $\Nhat=V$ does not vanish. Because $G$ commutes with $\Nhat$, this component is again a ground state of $G$. Consequently, $E$ is the lowest eigenvalue of the restriction of $G$ to the sector $\Nhat=V$. In this sector $G=H-\tfrac12UV$, and therefore $G\psi=E\psi$ for every $\psi\in\Gset$. This proves Lemma~\ref{lem:half}.

\section{The trial state}\label{app:trial}

\begin{alemma}\label{lem:cost}
Let $\sigma$ and $\tau$ be spin labels, and let $f_i(j)$, $i,j\in\Lambda$, be complex numbers with $\sum_j|f_i(j)|^2\le1$ for all $i$ and $\sum_i|f_i(j)|^2\le1$ for all $j$. Then the operator $F$ defined by Eq.~\eqref{eq:pair} satisfies
\begin{equation}
 \begin{aligned}
 \norm{[F^\dagger,[G,F]]}&\le\frac{C_{\Delta,U}}{\sqrt V},\\
 C_{\Delta,U}&=80U+32\Delta .
 \end{aligned}
\end{equation}
\end{alemma}
\begin{proof}
Let $\mathsf P=VF=\sum_{i,j}f_i(j)c_{j\tau}c_{i\sigma}$. By the CAR, $[c_{k\mu},\mathsf P]=0$ and
\begin{equation}
 [c_{k\mu}^\dagger,\mathsf P]=\delta_{\mu\tau}\,c_\sigma\bigl(f_{\cdot}(k)\bigr)-\delta_{\mu\sigma}\,c_\tau(f_k),
 \label{eq:firstcomm}
\end{equation}
where $f_\cdot(k)$ denotes the function $i\mapsto f_i(k)$. By Eq.~\eqref{eq:smeared} and the hypotheses, both operators on the right-hand side have norm at most one. Hence $\norm{[a,\mathsf P]}\le2$ for every field operator $a\in\{c_\alpha,c_\alpha^\dagger\}$, and by taking adjoints, $\norm{[\mathsf P^\dagger,a]}\le2$. Furthermore, $\sum_j|f_k(j)|\le\sqrt V$ by the Cauchy--Schwarz inequality, so that
\begin{equation*}
 \norm{[\mathsf P^\dagger,c_\tau(f_k)]}\le\sum_j|f_k(j)|\,\norm{[\mathsf P^\dagger,c_{j\tau}]}\le2\sqrt V .
\end{equation*}
The same bound holds for $c_\sigma(f_\cdot(k))$. Together with Eq.~\eqref{eq:firstcomm}, this gives $\norm{[\mathsf P^\dagger,[a,\mathsf P]]}\le4\sqrt V$ for every field operator $a$. Let $A=a_1\cdots a_q$ be a product of $q$ field operators. By the Leibniz rule, $[\mathsf P^\dagger,[A,\mathsf P]]$ is the sum of $q$ terms in which both commutators are applied to the same factor and of $q(q-1)$ terms in which they are applied to different factors. Therefore
\begin{equation*}
 \norm{[\mathsf P^\dagger,[A,\mathsf P]]}\le4\sqrt V\,q+4q(q-1)\le4q^2\sqrt V ,
\end{equation*}
which equals $64\sqrt V$ for $q=4$ and $16\sqrt V$ for $q=2$. The operator $G$ is the sum of $V$ terms $Un_{i\up}n_{i\dn}$, of at most $2\Delta V$ hopping terms $-c_{i\mu}^\dagger c_{j\mu}$, and of $2V$ terms $-\tfrac12Un_{i\mu}$. Hence
\begin{equation*}
 \norm{[\mathsf P^\dagger,[G,\mathsf P]]}\le(64U+32\Delta+16U)V^{3/2}=C_{\Delta,U}V^{3/2},
\end{equation*}
and the assertion follows upon division by $V^2$.
\end{proof}

\begin{alemma}\label{lem:trial}
Let $\rho>0$, and let $\psi\in\Gset$ satisfy $\lmax(\rho_2(\psi))\ge\rho V$. Then there exist spin labels $\sigma,\tau$ and coefficients $f_i(j)$ as in Lemma~\ref{lem:cost} such that $\rho/4\le\norm{F\psi}\le1$ and such that the unit vector $\chi=(\psi+F\psi)/\norm{\psi+F\psi}$ satisfies
\begin{equation}
 \av F\chi\ge\frac{\rho^2}{32},\qquad \Gamma(\chi)\le\frac{C_{\Delta,U}}{\sqrt V}.
\end{equation}
\end{alemma}
\begin{proof}
Let $\phi$ be a maximizer in Eq.~\eqref{eq:dual}. The sum over $\alpha=(i,\sigma)$ and $\beta=(j,\tau)$ in Eq.~\eqref{eq:dual} is the sum of four contributions, one for each choice of $(\sigma,\tau)$, and at least one of them is not smaller than $\rho V/4$. For this choice of $(\sigma,\tau)$ we set $A_{ij}=\ip{\phi}{c_{j\tau}c_{i\sigma}\psi}$ and $f_i(j)={A_{ij}}^*$. By Lemma~\ref{lem:rowcol} and the remarks following it, the hypotheses of Lemma~\ref{lem:cost} are satisfied and $\norm F\le1$. Moreover, $\ip{\phi}{F\psi}=V^{-1}\sum_{i,j}|A_{ij}|^2\ge\rho/4$, and hence $\rho/4\le\norm{F\psi}\le1$.

Since $[\Nhat,F]=-2F$, each of the vectors $\psi$, $F\psi$, and $F^2\psi$ is either zero or an eigenvector of $\Nhat$, with the eigenvalues $V$, $V-2$, and $V-4$, respectively. These vectors are therefore mutually orthogonal. Thus $\norm{\psi+F\psi}^2=1+\norm{F\psi}^2$ and $\ip{\psi+F\psi}{F(\psi+F\psi)}=\norm{F\psi}^2$, which gives Eq.~\eqref{eq:trial},
\begin{equation*}
 \av F\chi=\frac{\norm{F\psi}^2}{1+\norm{F\psi}^2}\ge\frac{(\rho/4)^2}2 .
\end{equation*}
By Lemma~\ref{lem:half}, $(G-E)\psi=0$, and hence $\Gamma(\chi)=\ip{F\psi}{(G-E)F\psi}/(1+\norm{F\psi}^2)\le\ip{F\psi}{(G-E)F\psi}$. Expanding the double commutator and using $(G-E)\psi=0$ once more, we find
\begin{align*}
 \av{[F^\dagger,[G,F]]}\psi={}&\ip{F\psi}{(G-E)F\psi}\\
 &+\ip{F^\dagger\psi}{(G-E)F^\dagger\psi},
\end{align*}
where both terms are nonnegative because $G\ge E$. The bound on $\Gamma(\chi)$, and thus Eq.~\eqref{eq:cost}, now follows from Lemma~\ref{lem:cost}.
\end{proof}

\section{Cyclic order and segments}\label{app:order}

The following lemma is a variant of a theorem of Sekanina~\cite{Sekanina1960}. We include a proof for completeness.

\begin{alemma}\label{lem:order}
The vertices of a finite connected graph can be enumerated as $v_0,\dots,v_{V-1}$ such that $d(v_q,v_{q+1})\le3$ for $0\le q<V-1$ and $d(v_{V-1},v_0)\le1$.
\end{alemma}
\begin{proof}
For $x\in\Lambda'\subseteq\Lambda$ we denote by $\mathcal C(x,\Lambda')$ the vertex set of the connected component of $x$ in the subgraph induced by $\Lambda'$. We show by induction on $|\Lambda'|$ that the elements of $\mathcal C(x,\Lambda')$ can be listed without repetition, starting at $x$ and ending at $x$ or at a neighbor of $x$, in such a way that consecutive entries have distance at most three in $\Lambda$. The lemma is the case $\Lambda'=\Lambda$.

If $x$ has no neighbor in $\Lambda'$, the list is $(x)$. Otherwise, let $y\in\Lambda'$ be a neighbor of $x$. Since the sets $\Lambda'\setminus\{x\}$ and $\Lambda'\setminus\mathsf b$ are smaller than $\Lambda'$, the induction hypothesis provides a list $\mathsf b=(y,\dots,b)$ of $\mathcal C(y,\Lambda'\setminus\{x\})$ and a list $\mathsf a=(x,\dots,a)$ of $\mathcal C(x,\Lambda'\setminus\mathsf b)$, both with the stated properties. We consider the list $\mathsf a$ followed by the reversed list $\mathsf b$,
\begin{equation*}
 (x,\dots,a,b,\dots,y).
\end{equation*}
This list has no repetitions, all its entries belong to $\mathcal C(x,\Lambda')$, and its last entry $y$ is a neighbor of $x$. The only new pair of consecutive entries satisfies $d(a,b)\le d(a,x)+d(x,y)+d(y,b)\le3$. It remains to show that the list contains all elements of $\mathcal C(x,\Lambda')$. If this were not the case, then by connectedness some vertex $w\in\Lambda'$ that is not in the list would be adjacent to an entry $w'$ of the list. If $w'\in\mathsf b$, then $w\ne x$ implies $w\in\mathcal C(y,\Lambda'\setminus\{x\})$. If $w'\in\mathsf a$, then $w\notin\mathsf b$ implies $w\in\mathcal C(x,\Lambda'\setminus\mathsf b)$. In both cases $w$ belongs to the list, which is a contradiction.
\end{proof}

For every graph we fix an enumeration as in Lemma~\ref{lem:order} and read its indices modulo $V$. For $1\le m\le V$, the \emph{segments of length $m$} are the $V$ sets $\{v_q,v_{q+1},\dots,v_{q+m-1}\}$, $0\le q<V$. Each segment consists of $m$ distinct vertices with mutual distances at most $3(m-1)$, and each vertex belongs to exactly $m$ segments of length $m$. Consequently, for every $g:\Lambda\to\mathbb R$,
\begin{equation}
 \frac1V\sum_{I}\frac1m\sum_{i\in I}g(i)=\frac1V\sum_{i\in\Lambda}g(i),
 \label{eq:segavg}
\end{equation}
where $I$ runs over the segments of length $m$. In particular, $m^{-1}\sum_{i\in I}g(i)\ge V^{-1}\sum_{i}g(i)$ for at least one segment. For $g(i)=\Re\av{P_i}\chi$ this is Eq.~\eqref{eq:segment}, because $V^{-1}\sum_i\Re\av{P_i}\chi=\av F\chi\ge c$. Finally, if $m=nk$, then the segment $\{v_q,\dots,v_{q+m-1}\}$ is the disjoint union of the $n$ segments $\{v_{q+(l-1)k},\dots,v_{q+lk-1}\}$, $l=1,\dots,n$, of length $k$.

\section{Local overlaps}\label{app:local}

In this Appendix we prove the main estimate underlying Lemma~\ref{lem:spin}. For a unit vector $\chi\in\Fock$, let $C=C_\chi$, and let $P$, $Q$, $X$, and $Y$ be as in Lemma~\ref{lem:blocks}. For operators $A$ and $B$ on $\Focks$ we define
\begin{align}
 \theta_\chi(A,B)&=\Re\Tr\bigl(XAYB^\dagger\bigr),\notag\\
 \theta_\chi(A)&=\theta_\chi(A,A)=\hs{X^{1/2}AY^{1/2}}^2 .
 \label{eq:theta}
\end{align}
Since $\theta_\chi(A,B)=\Re\ip{X^{1/2}AY^{1/2}}{X^{1/2}BY^{1/2}}$ and $\hs X=\hs Y=2$, the Cauchy--Schwarz inequality gives
\begin{equation}
 |\theta_\chi(A,B)|^2\le\theta_\chi(A)\,\theta_\chi(B),\qquad \theta_\chi(B)\le4\norm B^2 .
 \label{eq:thetaCS}
\end{equation}
Moreover, $\theta_\chi(\one)=\Tr XY=0$. We write $E_{ij}=a_i^\dagger a_j$.

\begin{alemma}\label{lem:local}
For every integer $L\ge0$ and every $\delta>0$ there is an $\eps>0$ such that $\theta_\chi(E_{ij})\le\delta$ for every graph, every unit vector $\chi\in\Fock$ with $\Gamma(\chi)\le\eps$, and all vertices $i,j$ with $d(i,j)\le L$.
\end{alemma}

The proof is given at the end of this Appendix. Lemma~\ref{lem:local} follows from the following statement~$(\ast)$: \emph{If $(\Lambda_n,\chi_n)_{n\in\mathbb N}$ is a sequence of graphs and unit vectors with $\Gamma(\chi_n)\to0$, and if $i_n,j_n\in\Lambda_n$ satisfy $d(i_n,j_n)\le L$, then $\theta_{\chi_n}(E_{i_nj_n})\to0$.} Indeed, if the lemma did not hold for some $L$ and $\delta$, then counterexamples with $\eps=1/n$ would form a sequence for which $(\ast)$ fails.

Until the end of this Appendix we fix a sequence $(\Lambda_n,\chi_n)$ with $\Gamma(\chi_n)\to0$. All objects depend on $n$, but we do not indicate this dependence. Limits are taken as $n\to\infty$, and a quantity is called \emph{bounded} if it is bounded uniformly in $n$. We call a sequence $A=(A_n)$ of operators on $\Focks$ \emph{local} if there are numbers $l$ and $\kappa$, independent of $n$, such that each $A_n$ is a linear combination of $\one$ and of at most $l$ operators $E_{ij}$, with coefficients of modulus at most $\kappa$. We call it \emph{null} if $\theta(A)\to0$. By Eq.~\eqref{eq:thetaCS}, $\theta(\cdot)^{1/2}$ is a seminorm. Hence finite sums of null sequences are null, and $\theta(A,B)\to0$ whenever $A$ is null and $B$ is bounded. The sequence $\one$ is null.

\begin{alemma}\label{lem:commutator}
Let $A$ and $B$ be local. Then $[T,A]$ is local, and the map $\Tcal(M)=AMB^\dagger$ on $\MM_2$ satisfies
\begin{align}
 [\LL,\Tcal](M)={}&[T,A]MB^\dagger+AM[T,B]^\dagger\notag\\
 &-U\sum_p\bigl(N_pAMB^\dagger N_p-AN_pMN_pB^\dagger\bigr),
 \label{eq:LT}
\end{align}
where $p$ runs over the endpoints of the operators $E_{ij}$ that occur in $A$ or $B$. In particular, the norm of $[\LL,\Tcal]$ as an operator on $(\MM_2,\hs\cdot)$ is bounded.
\end{alemma}
\begin{proof}
By the CAR, $[E_{pq},E_{ij}]=\delta_{qi}E_{pj}-\delta_{jp}E_{iq}$. Hence $[N_p,E_{ij}]=(\delta_{pi}-\delta_{pj})E_{ij}$ and, by Eq.~\eqref{eq:Ldef},
\begin{equation}
 [T,E_{ij}]=-\sum_{p\sim i}E_{pj}+\sum_{p\sim j}E_{ip},\qquad \norm{[T,E_{ij}]}\le2\Delta .
 \label{eq:TE}
\end{equation}
This shows that $[T,A]$ is local. Equation~\eqref{eq:LT} with the sum over all vertices $p$ follows directly from Eq.~\eqref{eq:Ldef}. If $p$ is not an endpoint of an operator $E_{ij}$ occurring in $A$ or $B$, then $N_p$ commutes with $A$ and $B$, and the corresponding summand vanishes. The number of the remaining summands is bounded, and each of the operators $A$, $B$, $[T,A]$, and $[T,B]$ is bounded. This proves the last assertion.
\end{proof}

We note that the bound on $[\LL,\Tcal]$ holds although the norm of $\LL$ itself grows with $V$.

\begin{alemma}\label{lem:resolvent}
Let $k=k_n\in\Lambda_n$ be vertices, and let $\Ncal(M)=N_kMN_k$ for $M\in\MM_2$. For $b\in\{0,U\}$ and $t>0$ let
\begin{equation}
 \LL_b=\LL+b\,\Ncal,\qquad R_b=(\one+t\LL_b)^{-1}.
\end{equation}
Then $R_b$ is a self-adjoint contraction on $\MM_2$, and $R_bM$ is positive semidefinite for every positive semidefinite $M\in\MM_2$. For every linear map $\Tcal$ on $\MM_2$,
\begin{equation}
 \Tcal R_0-R_b\Tcal=tR_b\bigl([\LL,\Tcal]+b\,\Ncal\Tcal\bigr)R_0 .
 \label{eq:res}
\end{equation}
Moreover, for every fixed $t>0$,
\begin{equation}
 \max\bigl(\hs{R_0X-X}^2,\hs{R_0Y-Y}^2\bigr)\le4t\,\Gamma(\chi)\to0 .
 \label{eq:R0X}
\end{equation}
\end{alemma}
\begin{proof}
The map $\Ncal$ is an orthogonal projection on $\MM_2$. Hence $\LL_b$ is self-adjoint and nonnegative, and $R_b$ is a self-adjoint contraction. Let $M\ge0$ and $Z=R_bM$, so that $Z+t\LL_b(Z)=M$. Since $\LL_b(Z^\dagger)=\LL_b(Z)^\dagger$, the matrix $Z^\dagger$ solves the same equation, and therefore $Z=Z^\dagger$. We write $Z=Z_+-Z_-$ with $Z_\pm\ge0$ and $Z_+Z_-=0$. By Lemma~\ref{lem:reflect} and $0\le b\le U$,
\begin{align*}
 \ip{Z_-}{\LL_b(Z_+)}={}&-U\sum_i\Tr(Z_-N_iZ_+N_i)\\
 &+b\Tr(Z_-N_kZ_+N_k)\le0 .
\end{align*}
Together with $\LL_b\ge0$ and $\ip{Z_-}{Z}=-\hs{Z_-}^2$, this gives
\begin{align*}
 0\le\Tr(Z_-M)={}&-\hs{Z_-}^2+t\ip{Z_-}{\LL_b(Z_+)}\\
 &-t\ip{Z_-}{\LL_b(Z_-)}\le-\hs{Z_-}^2 .
\end{align*}
Hence $Z_-=0$, that is, $R_bM\ge0$. Equation~\eqref{eq:res} is obtained by multiplying the identity $(\one+t\LL_b)\Tcal-\Tcal(\one+t\LL)=t([\LL,\Tcal]+b\,\Ncal\Tcal)$ by $R_b$ from the left and by $R_0$ from the right. Finally, since $(s/(1+s))^2\le s$ for $s\ge0$, the spectral theorem for $\LL$ gives $\hs{R_0X-X}^2\le t\El(X)$, and $\El(X)\le4\Gamma(\chi)$ by Lemma~\ref{lem:blocks}. The same argument applies to $Y$.
\end{proof}

The positivity of $R_b$ is an instance of the Beurling--Deny criterion~\cite{ReedSimon4}.

\begin{alemma}\label{lem:stationary}
Let $A$ and $B$ be local, and let $\Tcal(M)=AMB^\dagger$. Then
\begin{equation}
 \Re\ip{X}{[\LL,\Tcal](Y)}\to0 .
 \label{eq:stationary}
\end{equation}
\end{alemma}
\begin{proof}
By Eq.~\eqref{eq:res} with $b=0$ and $t=1$, and since $R_0$ is self-adjoint,
\begin{align*}
 \ip{R_0X}{[\LL,\Tcal](R_0Y)}={}&\ip{X}{\Tcal(R_0Y-Y)}\\
 &-\ip{R_0X-X}{\Tcal(Y)} .
\end{align*}
The right-hand side tends to zero by Eq.~\eqref{eq:R0X}, because $\Tcal$ is bounded. By Lemma~\ref{lem:commutator} and Eq.~\eqref{eq:R0X}, the left-hand side differs from $\ip{X}{[\LL,\Tcal](Y)}$ by a quantity that tends to zero.
\end{proof}

\begin{alemma}\label{lem:projection}
Let $A$ be local and null. Then $N_kA$ and $AN_k$ are null for every choice of vertices $k=k_n\in\Lambda_n$.
\end{alemma}
\begin{proof}
Let $\Tcal(M)=AMA^\dagger$ and $\mathcal K=[\LL,\Tcal]+U\Ncal\Tcal$. By Lemma~\ref{lem:commutator}, $\norm{\mathcal K}\le c_*$ with a constant $c_*$ that is independent of $n$ and $t$. The maps $\Tcal$, $\mathcal K$, $R_0$, and $R_U$ map Hermitian matrices to Hermitian matrices, so that all inner products below are real. Let $t>0$. By Eq.~\eqref{eq:res} with $b=U$,
\begin{align*}
 t\ip{R_UX}{\mathcal K(R_0Y)}&=\ip{X}{\Tcal(R_0Y)}-\ip{X}{R_U\Tcal(Y)}\\
 &\le\theta(A)+\ip{X}{\Tcal(R_0Y-Y)} .
\end{align*}
Here we have used that $\Tcal(Y)=AYA^\dagger\ge0$, that $R_U\Tcal(Y)\ge0$ by Lemma~\ref{lem:resolvent}, and that $X\ge0$. Since $A$ is null, the right-hand side tends to zero by Eq.~\eqref{eq:R0X}, and hence $\limsup\ip{R_UX}{\mathcal K(R_0Y)}\le0$ for every fixed $t$. Next, Eq.~\eqref{eq:res} for the identity map $\Tcal$ reads $R_0-R_U=tUR_U\Ncal R_0$. Thus $\norm{R_0-R_U}\le tU$ and
\begin{equation*}
 \bigl|\ip{(R_0-R_U)X}{\mathcal K(R_0Y)}\bigr|\le tU\hs X\,c_*\hs Y=4tUc_* .
\end{equation*}
Finally, by Eq.~\eqref{eq:R0X} and Lemmas~\ref{lem:commutator} and \ref{lem:stationary},
\begin{equation*}
 \ip{R_0X}{\mathcal K(R_0Y)}=\ip{X}{\mathcal K(Y)}+o(1)=U\theta(N_kA)+o(1).
\end{equation*}
Combining the three relations, we obtain $\limsup U\theta(N_kA)\le4tUc_*$. Since $t>0$ is arbitrary and $U>0$, the sequence $N_kA$ is null. This is the only place in the proof of Theorem~\ref{thm:main} where the strict inequality $U>0$ is used.

In order to treat $AN_k$, we note that $\theta_\chi(A)=\hs{Y^{1/2}A^\dagger X^{1/2}}^2$ and that all properties of the pair $(X,Y)$ used so far are symmetric under the exchange of $X$ and $Y$. Applying the result just proved to the pair $(Y,X)$ and to the local sequence $A^\dagger$, we find $\hs{Y^{1/2}N_kA^\dagger X^{1/2}}\to0$, that is, $AN_k$ is null.
\end{proof}

\begin{alemma}\label{lem:hopping}
Let $A$ be local and null. Then $[T,A]$ is null.
\end{alemma}
\begin{proof}
Let $B$ be local. By Lemmas~\ref{lem:commutator} and \ref{lem:stationary},
\begin{align*}
 &\theta([T,A],B)+\theta(A,[T,B])\\
 &\quad-U\sum_p\bigl[\theta(N_pA,N_pB)-\theta(AN_p,BN_p)\bigr]\to0 ,
\end{align*}
where $p$ runs over the endpoints occurring in $A$ and $B$, the number of which is bounded. By Eq.~\eqref{eq:thetaCS} and Lemma~\ref{lem:projection}, we have $|\theta(N_pA,N_pB)|^2\le4\norm B^2\theta(N_pA)\to0$, and in the same way $\theta(AN_p,BN_p)\to0$ and $\theta(A,[T,B])\to0$. Hence $\theta([T,A],B)\to0$ for every local $B$. The choice $B=[T,A]$ proves the lemma.
\end{proof}

\begin{proof}[Proof of Lemma~\ref{lem:local}]
We prove the statement~$(\ast)$ by induction on $L$. For $L=0$, the sequence $E_{jj}=N_j\one$ is null by Lemma~\ref{lem:projection}. Suppose that $(\ast)$ holds for some $L\ge0$, and let $k=k_n$ and $j=j_n$ be vertices with $d(k,j)\le L+1$. Since the sequence $(\Lambda_n,\chi_n)$ is arbitrary, the preceding lemmas and the induction hypothesis apply to each of its subsequences. For the indices $n$ with $d(k,j)\le L$ the assertion follows from the induction hypothesis, and we may therefore assume that $d(k,j)=L+1$ for all $n$. Let $i=i_n$ be a neighbor of $k$ on a shortest path from $k$ to $j$, so that $d(i,j)=L$ and $k\notin\{i,j\}$. Then $E_{ij}$ is null by the induction hypothesis, and $M=[T,E_{ij}]$ is null by Lemma~\ref{lem:hopping}. By Eq.~\eqref{eq:TE},
\begin{equation*}
 [N_k,M]=-E_{kj}-\mathbf 1_{k\sim j}\,E_{ik} ,
\end{equation*}
where $\mathbf 1_{k\sim j}=1$ if $k\sim j$ and $\mathbf 1_{k\sim j}=0$ otherwise. By Lemma~\ref{lem:projection}, the sequences $N_kM$ and $MN_k$ are null. Hence the local sequence $[N_k,M]$ is null, and by Lemma~\ref{lem:projection} so is $N_k[N_k,M]$. By the CAR, $N_kE_{kj}=E_{kj}$ and $N_kE_{ik}=0$ for $k\notin\{i,j\}$. Therefore $E_{kj}=-N_k[N_k,M]$ is null. This completes the induction and proves $(\ast)$, and hence the lemma.
\end{proof}

\section{Second moments and one-sided bounds}\label{app:moments}

Let $I\subseteq\Lambda$ be a set of $m$ vertices, let $(f_i)_{i\in I}$ be orbitals with $\hs{f_i}\le1$, and let $\chi\in\Fock$ be a unit vector with $C=C_\chi$ and with $P$, $Q$, $X$, and $Y$ as in Lemma~\ref{lem:blocks}. For $M\in\MM$ we define
\begin{equation}
 \beta_i(M)=a_iMa_i^\dagger,\qquad \BB_I(M)=\frac1m\sum_{i\in I}\beta_i(M).
\end{equation}
By Eq.~\eqref{eq:rep}, the operator $\eta_iS_i^-=\eta_ic_{i\dn}^\dagger c_{i\up}=h_iu_i$ is represented by $\beta_i$. Hence, for the staggered lowering operator $J_I^-=J_I^x-\ii J_I^y=m^{-1}\sum_{i\in I}\eta_iS_i^-$,
\begin{equation}
 \norm{J_I^-\chi}=\hs{\BB_I(C)} .
 \label{eq:JB}
\end{equation}

\begin{alemma}\label{lem:moment}
We have
\begin{equation}
 \hs{\BB_I(P)}^2+\hs{\BB_I(Q)}^2-2\norm{J_I^-\chi}^2=\frac1{m^2}\sum_{i,j\in I}\theta_\chi(E_{ij}) .
 \label{eq:momentid}
\end{equation}
Moreover, for every $m$ and every $\delta>0$ there is an $\eps>0$ such that
\begin{equation}
 \tfrac12\bigl(\hs{\BB_I(P)}^2+\hs{\BB_I(Q)}^2\bigr)\le\norm{J_I^-\chi}^2+\delta
 \label{eq:momentbound}
\end{equation}
for every graph, every set $I$ of $m$ vertices with mutual distances at most $3(m-1)$, and every unit vector $\chi$ with $\Gamma(\chi)\le\eps$.
\end{alemma}
\begin{proof}
For $M\in\MM$, the cyclicity of the trace gives $\ip{\beta_i(M)}{\beta_j(M)}=\Tr(M^\dagger E_{ij}ME_{ij}^\dagger)$. Expanding $\Tr(XE_{ij}YE_{ij}^\dagger)$ in the blocks~\eqref{eq:XY}, we obtain, with $E=E_{ij}$,
\begin{align*}
 \theta_\chi(E_{ij})={}&\Tr(PEPE^\dagger)+\Tr(QEQE^\dagger)\\
 &-\Tr(C^\dagger ECE^\dagger)-\Tr(CEC^\dagger E^\dagger) .
\end{align*}
The last two traces are complex conjugates of each other, and their real part is $\Re\ip{\beta_i(C)}{\beta_j(C)}$. Summing over $i,j\in I$ and using Eq.~\eqref{eq:JB}, we obtain Eq.~\eqref{eq:momentid}. The second assertion follows from Eq.~\eqref{eq:momentid} and Lemma~\ref{lem:local}, applied with $L=3(m-1)$ and with $2\delta$ in place of $\delta$.
\end{proof}

\begin{alemma}\label{lem:oneside}
For every vertex $i$ and every $D\in\MM$,
\begin{equation}
 \bigl|\Tr(C^\dagger a_iCD)\bigr|^2\le\norm D^2\,\ip{P}{\beta_i(P)} .
\end{equation}
\end{alemma}
\begin{proof}
With the singular-value decomposition $C=U_1\Sigma U_2^\dagger$ of Lemma~\ref{lem:blocks}, let $\widetilde A=\Sigma^{1/2}U_1^\dagger a_iU_1\Sigma^{1/2}$ and $\widetilde D=\Sigma^{1/2}U_2^\dagger DU_2\Sigma^{1/2}$. Then $\Tr(C^\dagger a_iCD)=\Tr(\widetilde A\widetilde D)$, and $|\Tr(\widetilde A\widetilde D)|\le\hs{\widetilde A}\hs{\widetilde D}$ by the Cauchy--Schwarz inequality. By the cyclicity of the trace, $\hs{\widetilde A}^2=\Tr(Pa_i^\dagger Pa_i)=\ip{P}{\beta_i(P)}$ and $\hs{\widetilde D}^2=\Tr(QD^\dagger QD)=\ip{DQ}{QD}\le\norm D^2\hs Q^2=\norm D^2$.
\end{proof}

For spin labels $s,s'$ and a unit vector $\xi$ we define the pair amplitudes and the particle--hole amplitude by
\begin{align}
 \Phi_{ss'}(\xi)&=\frac1m\sum_{i\in I}\av{c_{s'}(f_i)c_{is}}\xi ,\notag\\
 \Psi(\xi)&=\frac1m\sum_{i\in I}\av{h(f_i)u_i}\xi ,
 \label{eq:amplitudes}
\end{align}
where $h(g)=\sum_jg(j)h_j$. Thus $r_I(\xi)=\Re\Phi_{\sigma\tau}(\xi)$.

\begin{alemma}\label{lem:amplitudes}
We have $|\Phi_{\up\dn}(\chi)|^4\le\hs{\BB_I(P)}^2$ and $|\Psi(\chi)|^4\le\hs{\BB_I(P)}^2$.
\end{alemma}
\begin{proof}
Since $c_{j\dn}=\eta_jh_j^\dagger$, it follows from Eq.~\eqref{eq:rep} that the vectors $c_\dn(f_i)c_{i\up}\chi$ and $h(f_i)u_i\chi$ are represented by $a_iCD_i$ and $a_iCD_i'$, respectively, where $D_i=\sum_jf_i(j)\eta_ja_j$ and $D_i'=\sum_jf_i(j)a_j^\dagger$. By the CAR, $\norm{D_i}\le\hs{f_i}\le1$ and $\norm{D_i'}\le1$. Lemma~\ref{lem:oneside} gives $|\av{c_\dn(f_i)c_{i\up}}\chi|^2=|\Tr(C^\dagger a_iCD_i)|^2\le\ip{P}{\beta_i(P)}$. By the convexity of $|\cdot|^2$ and the Cauchy--Schwarz inequality,
\begin{equation*}
 |\Phi_{\up\dn}(\chi)|^2\le\frac1m\sum_{i\in I}\ip{P}{\beta_i(P)}=\ip{P}{\BB_I(P)}\le\hs{\BB_I(P)} ,
\end{equation*}
where we have used $\hs P=1$. The bound on $\Psi(\chi)$ is obtained in the same way, with $D_i'$ in place of $D_i$.
\end{proof}

Lemma~\ref{lem:amplitudes} and Eq.~\eqref{eq:momentbound} imply the following bound, which is used in the proof of Lemma~\ref{lem:spin}. For $m$, $\delta$, $\eps$, and $I$ as in Lemma~\ref{lem:moment}, and for every unit vector $\chi$ with $\Gamma(\chi)\le\eps$,
\begin{equation}
 \max\bigl(|\Phi_{\up\dn}(\chi)|^4,|\Psi(\chi)|^4\bigr)\le2\bigl(\norm{J_I^-\chi}^2+\delta\bigr) ,
 \label{eq:onesidefinal}
\end{equation}
uniformly in the orbitals with $\hs{f_i}\le1$. Equations~\eqref{eq:oneside} and \eqref{eq:compare} of the main text are Lemma~\ref{lem:amplitudes} and Eq.~\eqref{eq:momentid}, respectively.

\section{Proof of Lemma~\ref{lem:spin}}\label{app:spin}

\begin{alemma}\label{lem:rotations}
Let $\mathsf S=(\mathsf S_{ss'})$ be a unitary $2\times2$ matrix. Then there exist unitary operators $W_{\mathsf S}$ and $Z_{\mathsf S}$ on $\Fock$ that commute with $G$ and satisfy, for all vertices $i$ and spin labels $s$,
\begin{equation}
 W_{\mathsf S}^\dagger c_{is}W_{\mathsf S}=\sum_{s'}\mathsf S_{ss'}c_{is'}
 \label{eq:Wrot}
\end{equation}
and
\begin{align}
 Z_{\mathsf S}^\dagger u_iZ_{\mathsf S}&=\mathsf S_{11}u_i+\mathsf S_{12}h_i,\notag\\
 Z_{\mathsf S}^\dagger h_iZ_{\mathsf S}&=\mathsf S_{21}u_i+\mathsf S_{22}h_i .
 \label{eq:Zrot}
\end{align}
In particular, $\Gamma(W_{\mathsf S}\xi)=\Gamma(Z_{\mathsf S}\xi)=\Gamma(\xi)$ for all unit vectors $\xi$.
\end{alemma}
\begin{proof}
The operators $c'_{is}=\sum_{s'}\mathsf S_{ss'}c_{is'}$ satisfy the CAR and annihilate the vacuum. As in the proof of Lemma~\ref{lem:matrix}, the map that sends the basis generated from the vacuum by the operators $c_{is}'^\dagger$ to the basis generated by the operators $c_{is}^\dagger$ is a unitary operator $W_{\mathsf S}$ with $W_{\mathsf S}c'_{is}=c_{is}W_{\mathsf S}$, which is Eq.~\eqref{eq:Wrot}. Since $\mathsf S$ is unitary, $\sum_sc_{is}'^\dagger c'_{js}=\sum_sc_{is}^\dagger c_{js}$ for all $i$ and $j$. The hopping term, $n_i=n_{i\up}+n_{i\dn}$, and $n_{i\up}n_{i\dn}=\tfrac12(n_i^2-n_i)$ are functions of these operators, and hence $W_{\mathsf S}^\dagger GW_{\mathsf S}=G$. The operator $Z_{\mathsf S}$ is obtained in the same way, with $(u_i,h_i)$ in place of $(c_{i\up},c_{i\dn})$, with the vector $\Omega_\dn$ of Lemma~\ref{lem:matrix} in place of the vacuum, and with Eq.~\eqref{eq:Guh} in place of Eq.~\eqref{eq:H}. Here we use that $n_i^un_i^h=\tfrac12[(n_i^u+n_i^h)^2-(n_i^u+n_i^h)]$.
\end{proof}

The operators $W_{\mathsf S}$ are the global spin rotations, and the operators $Z_{\mathsf S}$ are the pseudospin rotations~\cite{YangZhang1990}. We shall use three consequences of Eq.~\eqref{eq:Wrot}. Let $\mathsf S\in SU(2)$, and let $O\in SO(3)$ be the rotation defined by $\mathsf S^\dagger\sigma^\ell\mathsf S=\sum_kO_{\ell k}\sigma^k$, where $\sigma^\ell$ are the Pauli matrices. Every $O\in SO(3)$ is obtained in this way. Since $S_i^\ell=\tfrac12\sum_{s,s'}c_{is}^\dagger\sigma^\ell_{ss'}c_{is'}$, we have
\begin{equation}
 W_{\mathsf S}^\dagger J_I^\ell W_{\mathsf S}=\sum_kO_{\ell k}J_I^k .
 \label{eq:Jrot}
\end{equation}
It follows that $\av{\Jb_I}{W_{\mathsf S}\xi}=O\av{\Jb_I}\xi$. Furthermore, since $O$ is orthogonal, the total variance
\begin{equation}
 \mathcal V(\xi)=\sum_\ell\Var_\xi(J_I^\ell)=\sum_\ell\norm{(J_I^\ell-\av{J_I^\ell}\xi)\xi}^2
\end{equation}
satisfies $\mathcal V(W_{\mathsf S}\xi)=\mathcal V(\xi)$. Finally, the matrix $\Phi(\xi)=(\Phi_{ss'}(\xi))$ of the amplitudes~\eqref{eq:amplitudes} satisfies $\Phi(W_{\mathsf S}\xi)=\mathsf S\,\Phi(\xi)\,\mathsf S^{\mathsf T}$. Since the columns of $\mathsf S$ are unit vectors, we have $\sum_s|\mathsf S_{ss'}|\le\sqrt2$, and therefore
\begin{equation}
 q(\xi)\le2\,q(W_{\mathsf S}\xi),\qquad q(\xi):=\max_{s,s'}|\Phi_{ss'}(\xi)| .
 \label{eq:qrot}
\end{equation}

\begin{proof}[Proof of Lemma~\ref{lem:spin}]
Let $a>0$, and let
\begin{equation}
 \kappa=\frac a{16},\qquad b=\frac{\kappa^4}{26} .
 \label{eq:constants}
\end{equation}
We fix $m$, denote by $\eps_m$ the number $\eps$ provided by Lemma~\ref{lem:moment} for this $m$ and for $\delta=b$, and set $V_m=m$. Let a graph with $V\ge m$, a segment $I$ of length $m$, spin labels $\sigma,\tau$, orbitals $(f_i)_{i\in I}$ with $\hs{f_i}\le1$, and a unit vector $\xi$ with $\Gamma(\xi)\le\eps_m$ be given. We assume that $r_I(\xi)\ge a$ and that $\Var_\xi(J_I^\ell)<b$ for all three values of $\ell$, so that $\mathcal V(\xi)<3b$, and we derive a contradiction.

We choose $\mathsf S\in SU(2)$ such that the rotation $O$ in Eq.~\eqref{eq:Jrot} maps the vector $\av{\Jb_I}\xi$ to a vector parallel to the $z$~axis, and we set $\xi'=W_{\mathsf S}\xi$. Then $\av{J_I^x}{\xi'}=\av{J_I^y}{\xi'}=0$, $\Gamma(\xi')=\Gamma(\xi)$, and $\mathcal V(\xi')<3b$. Consequently, $\norm{J_I^x\xi'}^2=\Var_{\xi'}(J_I^x)<3b$, the same bound holds for $J_I^y$, and
\begin{equation}
 \norm{J_I^-\xi'}^2\le2\norm{J_I^x\xi'}^2+2\norm{J_I^y\xi'}^2<12b .
 \label{eq:Jminus}
\end{equation}
By Eq.~\eqref{eq:onesidefinal}, we have $|\Phi_{\up\dn}(\xi')|^4\le2(12b+b)=\kappa^4$, that is,
\begin{equation}
 |\Phi_{\up\dn}(\xi')|\le\kappa .
 \label{eq:updown}
\end{equation}

We next consider the amplitude $\Phi_{\up\up}(\xi')$. For $\omega\in\{1,-1,\ii,-\ii\}$ let $\Theta_\omega=Z_{\mathsf S}$ with $\mathsf S=2^{-1/2}\bigl(\begin{smallmatrix}1&\omega^*\\-1&\omega^*\end{smallmatrix}\bigr)$, so that, by Eq.~\eqref{eq:Zrot},
\begin{equation}
 \Theta_\omega^\dagger u_i\Theta_\omega=\frac{u_i+\omega^* h_i}{\sqrt2},\qquad
 \Theta_\omega^\dagger h_i\Theta_\omega=\frac{\omega^* h_i-u_i}{\sqrt2}.
\end{equation}
For arbitrary vertices $i$ and $j$ it follows that
\begin{equation}
 2\,\Theta_\omega^\dagger h_ju_i\Theta_\omega=\omega^*(h_ju_i-u_jh_i)+(\omega^*)^2 h_jh_i-u_ju_i .
 \label{eq:fourphase}
\end{equation}
For $i=j$ the right-hand side equals $2\omega^* h_iu_i$ by the CAR. Hence $\Theta_\omega^\dagger J_I^-\Theta_\omega=\omega^* J_I^-$ and $\norm{J_I^-\Theta_\omega\xi'}=\norm{J_I^-\xi'}$. Since also $\Gamma(\Theta_\omega\xi')=\Gamma(\xi')$, Eqs.~\eqref{eq:onesidefinal} and \eqref{eq:Jminus} imply $|\Psi(\Theta_\omega\xi')|\le\kappa$ for each $\omega$. On the other hand, we multiply Eq.~\eqref{eq:fourphase} by $f_i(j)$, sum over $j$, take the expectation in $\xi'$, and average over $i\in I$. This gives
\begin{equation}
 2\Psi(\Theta_\omega\xi')=\omega^* A+(\omega^*)^2B-\Phi_{\up\up}(\xi'),
 \label{eq:fourphaseavg}
\end{equation}
where $A=m^{-1}\sum_{i\in I}\av{h(f_i)u_i-c_\up(f_i)h_i}{\xi'}$ and $B=m^{-1}\sum_{i\in I}\av{h(f_i)h_i}{\xi'}$ do not depend on $\omega$. Since $\sum_\omega\omega^*=\sum_\omega(\omega^*)^2=0$, summation over the four values of $\omega$ yields $\Phi_{\up\up}(\xi')=-\tfrac12\sum_\omega\Psi(\Theta_\omega\xi')$, and hence
\begin{equation}
 |\Phi_{\up\up}(\xi')|\le2\kappa .
 \label{eq:upup}
\end{equation}

In order to bound the remaining two amplitudes, let $\mathsf S_0=\bigl(\begin{smallmatrix}0&1\\-1&0\end{smallmatrix}\bigr)$ and $\xi''=W_{\mathsf S_0}\xi'$. The rotation associated with $\mathsf S_0$ by Eq.~\eqref{eq:Jrot} is $O=\mathrm{diag}(-1,1,-1)$. Hence $\xi''$ has all the properties of $\xi'$ that were used above, and Eqs.~\eqref{eq:updown} and \eqref{eq:upup} also hold for $\xi''$. Since $\Phi(\xi'')=\mathsf S_0\Phi(\xi')\mathsf S_0^{\mathsf T}$, we have $\Phi_{\up\dn}(\xi'')=-\Phi_{\dn\up}(\xi')$ and $\Phi_{\up\up}(\xi'')=\Phi_{\dn\dn}(\xi')$. Altogether, $q(\xi')\le2\kappa$. By Eq.~\eqref{eq:qrot}, we conclude that
\begin{equation*}
 a\le r_I(\xi)=\Re\Phi_{\sigma\tau}(\xi)\le q(\xi)\le2q(\xi')\le4\kappa=\frac a4 ,
\end{equation*}
which is a contradiction. Hence $\max_\ell\Var_\xi(J_I^\ell)\ge b$ with $b=a^4/(26\cdot16^4)$.
\end{proof}

\section{Proof of Lemma~\ref{lem:measure}}\label{app:measure}

Let $I$ be a segment of length $m$, let $(f_i)_{i\in I}$ be orbitals with $\hs{f_i}\le1$, and let
\begin{equation}
 D_I=\frac1{2m}\sum_{i\in I}\bigl(P_i+P_i^\dagger\bigr),\qquad r_I(\xi)=\av{D_I}\xi .
\end{equation}
Since $\norm{P_i}\le1$ and $\norm{S_i^\ell}=\tfrac12$, we have $\norm{D_I}\le1$ and $\norm{J_I^\ell}\le\tfrac12$. This proves the upper bound in Eq.~\eqref{eq:score} and shows that $r_I(\xi)\ge\Sc_I(\xi)-3a$. We begin with two auxiliary estimates.

\begin{alemma}\label{lem:root}
Let $J$ and $O$ be Hermitian operators with $\norm J\le1$, and let $K=(\tfrac12\one+\tfrac\nu4J)^{1/2}$ with $\nu\in\{1,-1\}$. Then
\begin{equation}
 \norm{[K,[K,O]]}\le\tfrac1{16}\norm{[J,[J,O]]} .
 \label{eq:rootbound}
\end{equation}
\end{alemma}
\begin{proof}
Since $K^2\ge\tfrac14\one$, we have $K\ge\tfrac12\one$. Let $\mathcal A(M)=KM+MK$. If $M$ is Hermitian and $\zeta$ is a unit eigenvector of $M$ for an eigenvalue $\lambda$ with $|\lambda|=\norm M$, then $\norm{\mathcal A(M)}\ge|\av{\mathcal A(M)}\zeta|=2|\lambda|\av K\zeta\ge\norm M$. Moreover, $\mathcal A([K,M])=[K^2,M]=[K,\mathcal A(M)]$ for every operator $M$. The operators $D=[K,[K,O]]$ and $\mathcal A(D)=[K^2,[K,O]]$ are Hermitian, and $\mathcal A(\mathcal A(D))=[K^2,[K^2,O]]=\tfrac1{16}[J,[J,O]]$. Applying the inequality $\norm{\mathcal A(M)}\ge\norm M$ to $M=D$ and to $M=\mathcal A(D)$, we obtain Eq.~\eqref{eq:rootbound}.
\end{proof}

\begin{alemma}\label{lem:JJ}
Let $J=J_I^\ell$ for some $\ell\in\{x,y,z\}$. Then
\begin{equation}
 \norm{[J,[J,D_I]]}\le\frac1m,\qquad \norm{[J,[J,J_I^k]]}\le\frac1m
 \label{eq:JJ}
\end{equation}
for $k\in\{x,y,z\}$, and
\begin{equation}
 \norm{[J,[J,G]]}\le\frac{16\Delta}m .
 \label{eq:JJG}
\end{equation}
\end{alemma}
\begin{proof}
For an orbital $g$ and a spin label $s$, the CAR give $[c_s(g),S_k^\ell]=\tfrac12g(k)\sum_{s'}\sigma^\ell_{ss'}c_{ks'}$, and for fixed $\ell$ and $s$ the sum consists of a single term. Hence $[c_s(g),J]$ equals $(2m)^{-1}$ times an operator of the form~\eqref{eq:smeareddef} whose coefficients have the modulus $|g(k)|$ for $k\in I$ and vanish otherwise. By Eq.~\eqref{eq:smeared},
\begin{equation}
 \norm{[c_s(g),J]}=\norm{[c_s(g)^\dagger,J]}\le\frac{\hs g}{2m} .
\end{equation}
By the Leibniz rule, $\norm{[J,O]}\le1/m$ whenever $O$ is a product of two such operators with $\hs g\le1$. This applies to $P_i$, to $P_i^\dagger$, and to $c_{is}^\dagger c_{is'}$. Therefore $\norm{[J,D_I]}\le1/m$ and $\norm{[J,J_I^k]}\le1/m$, and Eq.~\eqref{eq:JJ} follows from $\norm J\le\tfrac12$.

The operator $J$ commutes with $n_i$ and with $n_{i\up}n_{i\dn}$ for every $i$, and hence with the interaction and with $\Nhat$. Let $t=c_{i\mu}^\dagger c_{j\mu}$ be a hopping term, and let $J'$ be the sum of the at most two terms of $J$ that are located at $i$ or $j$. Then $[J,[J,t]]=[J',[J',t]]$ and $\norm{J'}\le1/m$, so that $\norm{[J,[J,t]]}\le4/m^2$. At most $4\Delta m$ hopping terms have an endpoint in $I$, and all other hopping terms commute with $J$. This proves Eq.~\eqref{eq:JJG}.
\end{proof}

\begin{proof}[Proof of Lemma~\ref{lem:measure}]
Let $\xi$ be a unit vector and let $J=J_I^\ell$ with $\Var_\xi(J)\ge b$. For $\nu=\pm1$ we write $K_\nu=(\tfrac12\one+\tfrac\nu4J)^{1/2}$, $p_\nu=\norm{K_\nu\xi}^2$, and $\xi_\nu=K_\nu\xi/\sqrt{p_\nu}$, in accordance with the main text. Then $K_+^2+K_-^2=\one$ and $p_\nu=\tfrac12+\tfrac\nu4\av J\xi\ge\tfrac14$. We denote by $\EE g=\sum_\nu p_\nu g_\nu$ the average of a quantity $g_\nu$ over the two outcomes.

Since $K_\nu$ commutes with $J$, we have $p_\nu\av J{\xi_\nu}=\av{JK_\nu^2}\xi=\tfrac12\av J\xi+\tfrac\nu4\av{J^2}\xi$, which gives Eq.~\eqref{eq:shift}. As $p_+p_-\le\tfrac14$, it follows that
\begin{equation}
 \EE\bigl(\av J{\xi_\nu}-\av J\xi\bigr)^2=\frac{\Var_\xi(J)^2}{16\,p_+p_-}\ge\frac{b^2}4 .
 \label{eq:gain}
\end{equation}
For a Hermitian operator $O$, the relations $p_\nu\av O{\xi_\nu}=\av{K_\nu OK_\nu}\xi$ and $\sum_\nu K_\nu^2=\one$ give Eq.~\eqref{eq:disturbmain}, and Lemma~\ref{lem:root} implies
\begin{equation}
 \bigl|\EE\av O{\xi_\nu}-\av O\xi\bigr|\le\tfrac1{16}\norm{[J,[J,O]]} .
 \label{eq:disturbbound}
\end{equation}
By Lemma~\ref{lem:JJ}, the three quantities
\begin{equation}
 \bigl|\EE r_I(\xi_\nu)-r_I(\xi)\bigr|,\quad
 \bigl|\EE\av{J_I^k}{\xi_\nu}-\av{J_I^k}\xi\bigr|,\quad
 \bigl|\EE\Gamma(\xi_\nu)-\Gamma(\xi)\bigr|
 \label{eq:errors}
\end{equation}
are therefore bounded by $e_m=8(1+\Delta)/m$, for each $k\in\{x,y,z\}$.

Let $\mu_k=\av{J_I^k}\xi$ and $\mu_{k,\nu}=\av{J_I^k}{\xi_\nu}$. For each $k$ we have
\begin{equation*}
 \EE\mu_{k,\nu}^2-\mu_k^2=\EE(\mu_{k,\nu}-\mu_k)^2+2\mu_k\,\EE(\mu_{k,\nu}-\mu_k) .
\end{equation*}
The first term on the right-hand side is nonnegative, and for $k=\ell$ it is at least $b^2/4$ by Eq.~\eqref{eq:gain}. The second term is at least $-2e_m$, by the bound on the quantities~\eqref{eq:errors} and $|\mu_k|\le1$. Summing over $k$ and using $a\le1$, we obtain
\begin{align*}
 \EE\Sc_I(\xi_\nu)&\ge\Sc_I(\xi)+\tfrac14ab^2-(1+6a)e_m\\
 &\ge\Sc_I(\xi)+\tfrac14ab^2-7e_m .
\end{align*}
Let $\xi_\star$ be the vector $\xi_\nu$ with the larger value of $\Sc_I$. This value is not smaller than the average, which gives the first inequality in Eq.~\eqref{eq:increase}. Finally, since $\Gamma\ge0$ and $p_\nu\ge\tfrac14$, both vectors satisfy $\Gamma(\xi_\nu)\le\EE\Gamma(\xi_\nu)/p_\nu\le4(\Gamma(\xi)+e_m)$.
\end{proof}

It remains to prove Eq.~\eqref{eq:sub}. If the segment $I$ of length $m=nk$ is the disjoint union of the segments $I_1,\dots,I_n$ of length $k$ (Appendix~\ref{app:order}), then $D_I=n^{-1}\sum_qD_{I_q}$ and $\Jb_I=n^{-1}\sum_q\Jb_{I_q}$. Hence $r_I(\xi)$ and $\av{\Jb_I}\xi$ are the averages of the numbers $r_{I_q}(\xi)$ and of the vectors $\av{\Jb_{I_q}}\xi$, respectively, and Eq.~\eqref{eq:sub} follows from the convexity of the function $x\mapsto|x|^2$ on $\mathbb R^3$.

\section{Proof of Theorem~\ref{thm:main}}\label{app:main}

Fix $U>0$ and $\Delta$. Suppose that for some $\rho>0$ there are arbitrarily large graphs with a ground state satisfying Eq.~\eqref{eq:opposite}. Set
\begin{equation}
 c=\frac{\rho^2}{32},\quad a=\min\Bigl(\frac c4,1\Bigr),\quad
 b=b(a),\quad \gamma=\frac{ab^2}{8} .
\end{equation}
The constant $b>0$ in Lemma~\ref{lem:spin} is independent of $m$, so the same is true of $\gamma$. For each $m$, we may increase $V_m$ to at least $m$ and decrease $\eps_m$ to at most $1/m$ without affecting the lemma.

\textit{Bounds on the suprema.}---For a fixed $m$, consider all connected bipartite graphs of maximum degree at most $\Delta$, segments $I$ of length $m$, spin labels $\sigma,\tau$, orbitals with $\hs{f_i}\le1$ for $i\in I$ and unit vectors $\xi\in\Fock$ satisfying
\begin{equation}
 V\ge V_m,\qquad \Gamma(\xi)\le\eps_m,\qquad \Sc_I(\xi)\ge4a .
 \label{eq:eligible}
\end{equation}
To see that this set is nonempty, choose a graph satisfying Eq.~\eqref{eq:opposite} with $V\ge\max(V_m,C_{\Delta,U}^2/\eps_m^2)$. By Lemma~\ref{lem:trial} and Eq.~\eqref{eq:segavg}, we obtain a unit vector $\chi$ and a segment of length $m$ with
\begin{align}
 \Gamma(\chi)&\le C_{\Delta,U}/\sqrt V\le\eps_m ,\\
 \Sc_I(\chi)&\ge r_I(\chi)\ge c\ge4a .
\end{align}
Thus the supremum $M_m$ in Eq.~\eqref{eq:optima} exists, and Eq.~\eqref{eq:score} gives $4a\le M_*\le M_m\le1+3a$. We use $\chi$ only to establish nonemptiness. The argument below applies to any unit vector satisfying Eq.~\eqref{eq:eligible} with $\Sc_I(\xi)$ sufficiently close to $M_m$.

\textit{Choice of lengths.}---By the definition of the infimum, there exists $k$ with $M_k<M_*+\gamma/2$. The energy bound in Lemma~\ref{lem:measure} can exceed $\eps_m$ even when the initial state satisfies Eq.~\eqref{eq:eligible}. For the comparison at length $k$ we need only meet the fixed tolerance $\eps_k>0$. Choose a multiple $m=nk\ge V_k$ large enough that
\begin{equation}
 \eps_m\le\eps_k/8,\qquad
 e_m=\frac{8(1+\Delta)}m\le\min(\eps_k/8,\gamma/7).
\end{equation}
Then Eq.~\eqref{eq:twolengths} holds. At this length $m$, the definition of the supremum provides a choice in Eq.~\eqref{eq:eligible} with
\begin{equation}
 \Sc_I(\xi)>M_m-\gamma/2\ge M_*-\gamma/2 .
 \label{eq:nearoptimum}
\end{equation}
Neither extremum in Eq.~\eqref{eq:optima} needs to be attained.

\textit{One measurement.}---By Eq.~\eqref{eq:score}, $r_I(\xi)\ge\Sc_I(\xi)-3a\ge a$. Lemma~\ref{lem:spin} gives a component $J_I^\ell$ with variance at least $b$. Applying Lemma~\ref{lem:measure} to this component and using $ab^2/4=2\gamma$, we obtain
\begin{align}
 \Sc_I(\xi_\star)&\ge\Sc_I(\xi)+2\gamma-7e_m
 \ge\Sc_I(\xi)+\gamma ,\\
 \Gamma(\xi_\star)&\le4\bigl(\Gamma(\xi)+e_m\bigr)
 \le4(\eps_m+e_m)\le\eps_k .
\end{align}
Equation~\eqref{eq:nearoptimum} now gives $\Sc_I(\xi_\star)>M_*+\gamma/2>M_k$.
By Eq.~\eqref{eq:sub}, some $I_q$ of length $k$ satisfies $\Sc_{I_q}(\xi_\star)\ge\Sc_I(\xi_\star)>M_k\ge4a$. We keep the graph, $\xi_\star$, the spin labels and the orbitals $f_i$ for $i\in I_q$ unchanged. In particular, the second electron may still be anywhere on the graph. Since $V\ge m\ge V_k$ and $\Gamma(\xi_\star)\le\eps_k$, all three conditions in Eq.~\eqref{eq:eligible} hold at length $k$. We conclude that
\begin{equation}
 M_k<\Sc_I(\xi_\star)\le\Sc_{I_q}(\xi_\star)\le M_k ,
 \label{eq:impossible}
\end{equation}
a contradiction. This proves Theorem~\ref{thm:main}.

\section{Formal verification}\label{app:lean}

The proof has been formalized in the Lean~4 proof assistant~\cite{Lean4} (version~4.36.0) on the basis of the Mathlib library~\cite{Mathlib}. The source code is available at Ref.~\cite{Zenodo}. The formalization comprises about 7900 lines and is self-contained apart from Mathlib. The model is defined from first principles. A graph has the vertex set $\{0,\dots,V-1\}$, a symmetric adjacency relation with at most $\Delta$ neighbors per vertex, and a path between any two vertices. The Fock space is the space of complex functions on the sets of occupied spin orbitals, and the annihilation operators are defined with the Jordan--Wigner signs. Ground states are normalized vectors with exactly $V$ particles that minimize the energy functional of the Hamiltonian~\eqref{eq:H} among all such vectors, and the matrix~\eqref{eq:rho2} is defined as the Gram matrix of the vectors $c_\beta c_\alpha\psi$. The final statement reads
\begin{quote}
\raggedright\small\ttfamily
theorem full\_eigenvalue\_limit\_eps\\
\quad\quad ($\Delta$ :\ $\mathbb N$) (hu :\ 0 < U) :\\
\quad $\forall\,\varepsilon$ :\ $\mathbb R$, 0 < $\varepsilon$ $\to$ $\exists$ N :\ $\mathbb N$,\\
\quad $\forall$ G :\ Graph $\Delta$, N $\le$ G.n $\to$ G.Bipartite $\to$\\
\quad $\forall$ x :\ State G, GroundState U x $\to$\\
\quad largestFullEigenvalue x < $\varepsilon$ * (G.n :\ $\mathbb R$)
\end{quote}
which is Theorem~\ref{thm:main}. It depends only on the three standard axioms of Lean (\code{propext}, \code{Classical.choice}, and \code{Quot.sound}). Table~\ref{tab:lean} lists the declarations that correspond to the main statements of the proof. All of them belong to the namespace \code{Hubbard.GraphPair}.

\begin{table}[b]
\caption{Statements of the proof and the corresponding Lean declarations.}
\label{tab:lean}
\begin{ruledtabular}
\begin{tabular}{ll}
Statement & Lean declaration\\
\hline
Theorem~\ref{thm:main} & \code{full\_eigenvalue\_limit\_eps}\\
Equation~\eqref{eq:limit} & \code{full\_eigenvalue\_limit}\\
Equations~\eqref{eq:rayleigh} and \eqref{eq:main} & \code{full\_rayleigh}\\
Lemma~\ref{lem:half} & \code{Reflect.grand\_minimal}\\
Lemma~\ref{lem:blocks} & \code{Reflect.spin\_polar}\\
Lemma~\ref{lem:cost} & \code{Cost.cost\_bound}\\
Lemma~\ref{lem:trial}, Eq.~\eqref{eq:segment} & \code{segment\_trial}\\
Lemma~\ref{lem:order} & \code{cyclic\_order}\\
Lemma~\ref{lem:resolvent} & \code{Reflect.psd\_smooth}\\
Lemma~\ref{lem:projection} & \code{Reflect.resolvent\_project}\\
Lemma~\ref{lem:local} & \code{Reflect.polar\_link}\\
Lemma~\ref{lem:moment} & \code{Reflect.spin\_moment\_uniform}\\
Equation~\eqref{eq:onesidefinal} & \code{one\_sided}\\
Eqs.~\eqref{eq:fourphaseavg}, \eqref{eq:upup} & \code{recover\_same}\\
Lemma~\ref{lem:spin} & \code{forces\_variance}\\
Lemma~\ref{lem:root} & \code{Reflect.root\_bound}\\
Lemma~\ref{lem:measure}, Appendix~\ref{app:main} & \code{Reflect.Measurement.exclude}\\
Contradiction with Eq.~\eqref{eq:opposite} & \code{no\_persistent}, \code{channel\_bound}\\
\end{tabular}
\end{ruledtabular}
\end{table}

\end{document}